\pdftrailerid{}
\documentclass[sigconf,nonacm]{acmart}
\usepackage{amsmath}
\usepackage{booktabs}
\input{claims.tex}
\def\buildmarker{conference-neutral-preprint}

\begin{document}
\title{Encrypted Top-p Sampling: An Output-Distribution Audit and a CKKS Threshold Sampler}
\author{Ye Ye}
\email{yy4820@nyu.edu}
\affiliation{\institution{}\country{}}
\author{Weicheng Wang}
\authornote{Corresponding author.}
\email{weichengw95@gmail.com}
\affiliation{\institution{}\country{}}
\renewcommand{\shortauthors}{Ye and Wang}

\begin{abstract}
An encrypted language-model service that returns only a sampled token must choose it without decrypting the logits. A published encrypted decoder claims to reproduce top-p. We show that input-independent noise followed by argmax cannot do so for $V\geq3$ tokens and $1/V<p<1$. With exact argmax, the printed noise law confines the output to a fixed one-logit window. On full-vocabulary teacher-forced logits from eight models and six datasets, its mean total variation distance from top-p at $p=0.9$ ranges from \cv{m1.tv.TF.lo} to \cv{m1.tv.TF.hi}. In generation it resembles greedy decoding, reducing writing diversity and pass@$k$. We present a CKKS threshold sampler and give conditions under which its decisions agree with exact arithmetic. The original scored run completed \cv{ck.completed} of \cv{ck.n.pos} positions. After repair, the sparse-secret circuit completed \cv{e8.n} held-out positions without an out-of-nucleus draw. In the uniform-secret scored run, \cv{ut.inH} of \cv{ut.draws} draws were clean and inside the nucleus. Under sparse secrets, the first sample cost \cv{so.ratio.first} times as much as our softmax-only comparator.

\end{abstract}
\maketitle
\hypersetup{pdfsubject={\buildmarker}}

\section{Introduction}
\label{sec:intro}

A client may want a language model to summarize a confidential document without showing the document to the server that runs the model. Homomorphic encryption (HE) lets the server evaluate the model on an encrypted prompt~\cite{zimerman2024,rho2025arch,nexus2025}. The model produces a score, or \emph{logit}, for each candidate token. If the service can disclose those scores, the client can decrypt them and choose the next token locally. But returning the logits can disclose information about the model~\cite{carlini2024stealing,finlayson2024logits}. A service that intends to return only the selected token has to make the choice while the scores are still encrypted.

Plaintext libraries such as Transformers, vLLM and SGLang offer \emph{top-p}, also called nucleus sampling~\cite{wolf2020transformers,kwon2023vllm,zheng2024sglang,holtzman2020}. It keeps the shortest prefix of tokens in descending probability order whose mass reaches $p$, then samples in proportion to their probabilities. The rule discards the low-probability tail without committing to the most likely token. Whether an encrypted service implements the same rule is a question about the entire output distribution, not just whether its draws come from the right set.

Comparisons in CKKS require approximation and add depth to a circuit~\cite{cheon2020comp}. Avitan et al.~\cite{avitan2025} avoid sorting: their Algorithm~3 adds noise in $(0,1)$ to the logits and uses CutMax, a polynomial argmax. We call this procedure \textsc{BetaCut}. Their paper claims that it retains the exact distributional behavior of nucleus sampling and reports no out-of-nucleus draw in 100{,}000 trials. It is the only encrypted top-p implementation reported in the papers we found. The authors' implementation is not public, so we analyze the algorithm as printed.

\begin{figure}[t]
\centering
\includegraphics[width=\linewidth]{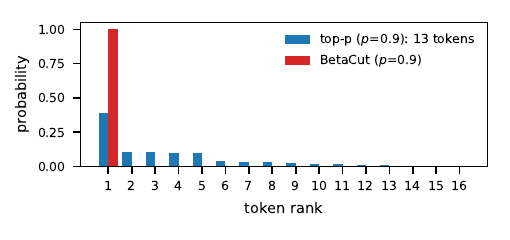}
\caption{Top-p and the printed sampler at $p=0.9$ on one Mistral-7B position from WritingPrompts. The illustration uses the first position in file order with a nucleus of 8 to 14 tokens and top-token probability below one half. The TV distance is \cv{fx.tv}; Figure~\ref{fig:heatmap} gives means over positions.}
\Description{Bar chart over the 16 most likely tokens.}
\label{fig:example}
\end{figure}

Consider logits $0$ and $-0.5$ at $p=0.5$. Top-p selects only the first token; the printed noise law followed by exact argmax selects the second with probability $1/8$. Conversely, for logits $0$ and $-1.5$ at $p=0.9$, both tokens belong to the nucleus, but noise in $(0,1)$ cannot make the second win. The boundary depends on the gap in logits rather than the cumulative mass. Figure~\ref{fig:example} shows a Mistral-7B position at $p=0.9$ where the nucleus contains \cv{fx.k} tokens. The top token has softmax probability \cv{fx.qtop} (\cv{fx.qtopren} after renormalization), but the printed sampler gives it probability \cv{fx.bctop}.

An out-of-nucleus count cannot detect the second error. Existing encrypted softmax samplers do not attempt to implement top-p~\cite{hyperion2026,rho2025tsp}; Rho et al.~\cite{rho2025tsp} discuss the difficulty of threshold-based sampling under CKKS. EDEN~\cite{eden2025} sketches a nucleus filter but does not report an implementation. We ask what the printed sampler actually computes, when the difference matters, and what an encrypted decoder has to compute to approximate top-p.

\begin{itemize}
\item \textbf{Distribution.} We derive the output law of \textsc{BetaCut} and show that its support is independent of $p$. A fixed noise law, even with correlated noise, cannot realize top-p in the regime of Theorem~\ref{thm:impossible}.
\item \textbf{Measurement.} We compare the printed sampler with top-p over full vocabularies on \cv{m1.n.models} models, six datasets and \cv{m1.n.positions} positions. At the published setting it resembles greedy decoding on the models we tested. It reduces writing diversity and the benefit of drawing several samples for reasoning and code, without a clear decrease in single-sample accuracy (Sections~\ref{sec:method}--\ref{sec:results}).
\item \textbf{Threshold sampling.} We implement \textsc{ThreshTop}, which searches for the cutoff instead of sorting, and state when its approximate decisions agree with exact arithmetic. In the original scored CKKS run, the softmax renormalized over the hard mask was within TV $0.01$ of top-p on each completed position. We distinguish generation in plaintext simulation from the CKKS position-level runs and compare the cost against softmax-only sampling, the printed sampler and an extrapolation from measured encrypted sorting layers (Section~\ref{sec:fix}).
\end{itemize}

\section{Background}
\label{sec:background}

\subsection{Private LLM inference with homomorphic encryption}
The client encrypts its prompt and holds the decryption key. The server evaluates the model on ciphertexts and returns an encrypted result~\cite{cheon2017ckks,zimerman2024,rho2025arch,nexus2025}. CKKS~\cite{cheon2017ckks} packs a vector of $s$ real numbers into one ciphertext and supports slot-wise addition and multiplication, as well as cyclic rotations. The arithmetic is approximate. Multiplications use up levels in the modulus chain; bootstrapping refreshes the budget at a cost~\cite{cheon2018boot}. The circuit has no native comparison of encrypted reals. A polynomial can approximate a comparison, but its multiplicative depth affects how often the circuit needs a refresh~\cite{cheon2019comp,cheon2020comp}.

Choosing one token from $V$ logits is itself a bottleneck~\cite{nexus2025,avitan2025}. Even greedy decoding needs an argmax over the vocabulary. Existing HE approaches implement argmax~\cite{nexus2025,avitan2025}, sample from the full softmax by inverse transform~\cite{hyperion2026,rho2025tsp}, or use TFHE for token selection~\cite{tyche2026}. Secure multiparty computation (MPC) instead evaluates operations on secret shares~\cite{puma2023,nimbus2024,secformer2024,mpcformer2023,post2025}.

\subsection{Decoding operators and their contracts}
Let $x\in\mathbb{R}^V$ be the logits of the next token and $T>0$ the temperature.
The model distribution is $q=\mathrm{softmax}(x/T)$.
We call a rule that maps $(x,T)$ and its parameters to a distribution over tokens a \emph{decoding operator}. We call the distribution it specifies its \emph{contract}.

\begin{definition}[Top-p contract]
\label{def:topp}
Order the tokens by decreasing $q_i$, breaking ties by index.
The nucleus $N_p(x)$ is the shortest prefix of this order whose total mass is at least $p$~\cite{holtzman2020}.
The top-p operator samples token $i$ with probability $\pi_p(i)=q_i/q(N_p)$ for $i\in N_p$ and $0$ otherwise.
\end{definition}

Top-p discards the tail and renormalizes what remains. Holtzman et al.~\cite{holtzman2020} motivate this choice by contrasting the effects of tail draws from the full softmax with repetitive greedy continuations. Top-k retains a fixed number of tokens~\cite{fan2018}, while min-p retains tokens whose probability is at least a fraction of the top token's~\cite{nguyen2024minp}. Other truncation rules use an entropy-dependent threshold or local typicality~\cite{hewitt2022,meister2023typical}.
Our plaintext reference reproduces the Transformers top-p implementation, which sorts and accumulates mass~\cite{wolf2020transformers}. It uses the implementation's position-based tie handling. The threshold sampler in Section~\ref{sec:fix} instead retains the whole group if tied logits straddle the cutoff.

\subsection{Gumbel-max and the printed Beta-noise sampler}
The Gumbel-max trick turns sampling into an argmax: if $G_i$ are i.i.d.\ standard Gumbel variables, then $\arg\max_i(x_i/T+G_i)$ follows $q$ exactly~\cite{maddison2014}.
For an HE circuit, this means the server can generate the noise in plaintext and use one encrypted argmax.

Avitan et al.~\cite{avitan2025} use this structure with a different noise law. Their CutMax operator approximates argmax through rounds of standardization and powers. For nucleus sampling they propose Algorithm~3, which we call \textsc{BetaCut}: draw $G_i\sim\mathrm{Beta}(\alpha,1)$ i.i.d.\ with $\alpha=\ln(1-p)/\ln p$, add $G$ to the logits, and return CutMax of the sum.
The choice of $\alpha$ makes $\Pr[G_i>p]=p$ for one variable. This statement concerns a single noise draw, not which noisy logit wins.
After Algorithm~3, the paper states that the method keeps sampling inside the nucleus ``while maintaining exact distributional behavior''; in its conclusion it says that the method can ``provably restrict sampling to the desired token set''~\cite{avitan2025}.
Observation~$3.4$ generalizes the formula to $(p,q)$. The Figure~5 caption reports $\alpha=0.486$ at $(p,q)=(0.9,0.95)$, but the formula gives $\ln(1-q)/\ln p\approx28.4$. We report the Algorithm~3 setting and the caption setting separately. The paper reports zero violations at $p=0.9$ across 100 prompts with 1{,}000 draws each.

\subsection{Setting, threat model and scope}
The client encrypts the prompt; an honest-but-curious server evaluates the model and sampler and returns an encrypted one-hot vector. The client decrypts it to obtain the token and encrypts the next step's input. The setting exposes the number of generated tokens and whether the client asks for a retry. On the other side, the intended output to the client is the sampled token, rather than logits, which can reveal information about the model's output layer~\cite{carlini2024stealing,finlayson2024logits}. The server chooses fresh plaintext randomness independently of the prompt, for instance the uniform $v$ in inverse-transform sampling.

We study the output distribution and the cost of computing it; we do not test attacks. Section~\ref{sec:discussion} separates what the decrypted vector reveals from the circuit privacy of the ciphertext. Appendix~\ref{app:ckksparams} gives the parameters and the security caveat for the sparse-secret runs.

\section{Why Noise and Argmax Cannot Implement Top-p}
\label{sec:contract}

We start with exact argmax to isolate the effect of the noise law, then ask whether the polynomial approximation changes the result.

\subsection{What the printed operator samples}
We first idealize CutMax as an exact argmax; Section~\ref{sec:contract-cutmax} removes this assumption.
Write $z=x/T$, $z_{\max}=\max_j z_j$ and $d_i=z_{\max}-z_i\geq 0$ for the gap of token $i$.

\begin{proposition}[Support]
\label{prop:support}
Under exact argmax, \textsc{BetaCut} selects token $i$ with positive probability if and only if $d_i<1$.
The support does not depend on $p$.
\end{proposition}

\begin{proof}
The noise lies in $(0,1)$.
If $d_i\geq 1$, then $z_i+G_i<z_i+1\leq z_{\max}<z_{\max}+G_{\max}$ for a maximizing index, so $i$ never wins.
If $d_i<1$, pick $\epsilon<(1-d_i)/2$; the event $G_i>1-\epsilon$ and $G_j<\epsilon$ for all $j\neq i$ has positive probability, and on it $i$ wins strictly.
\end{proof}

The output is confined to logits less than one unit below the maximum after temperature scaling. This is the support of min-p at ratio $e^{-1}$ except at $d_i=1$, which min-p includes. Top-p can include or exclude a token at a different cutoff because its cutoff depends on cumulative mass.
For $z=(0,-0.5)$ and $p=0.5$, the nucleus contains only the first token. With $\alpha=1$, the second wins on a triangle of area $(1-0.5)^2/2=1/8$.
For $z=(0,-1.5)$ and $p=0.9$, both tokens are in the nucleus, but the second has zero probability under \textsc{BetaCut}.

The support alone does not determine the probabilities of the selected tokens.
Let $F(s)=\min(s,1)^\alpha$ for $s>0$ be the CDF of one noise variable.
Conditioning on the winning score and substituting $v=t^\alpha$ gives, for every candidate $i$,
\begin{equation}
\label{eq:exact}
P(i)=\int_0^{(1-d_i)^\alpha}\frac{v^{1/\alpha}\,R(v)}{d_i+v^{1/\alpha}}\,dv,\qquad R(v)=\prod_{j\neq i^\ast,\,d_j<1}F\!\left(d_j+v^{1/\alpha}\right),
\end{equation}
where $i^\ast$ is any maximizing index and the product runs over all candidates other than $i^\ast$, including $i$ itself.
The formula follows by conditioning on the winning noisy score $s\in(0,1)$ above $z_{\max}$: token $i$ wins with density $f(s+d_i)\prod_{j\neq i}F(s+d_j)$; writing $\prod_{j\neq i}F=F(s)\,R/F(s+d_i)$ and substituting $v=s^\alpha$ gives~\eqref{eq:exact}, and for $i=i^\ast$ the ratio in the integrand is one (Appendix~\ref{app:proofs}).
The integrand is smooth between the breakpoints $(1-d_j)^\alpha$, so we evaluate~\eqref{eq:exact} to double precision with composite Gauss--Legendre quadrature (Section~\ref{sec:method}).
As $p$ approaches $1$, $\alpha=\ln(1-p)/\ln p$ grows and the noise concentrates near $1$. Nearly equal perturbations do little to change the ordering. At $p=0.9$, $\alpha$ is about $21.9$.

\subsection{An impossibility result}
Could a different noise law recover top-p? The obstruction is not the shape of the Beta distribution.

\begin{definition}[Noise-and-argmax sampler]
A noise-and-argmax sampler fixes a joint distribution $\mathcal{D}$ on $\mathbb{R}^V$ that may depend on $p$, $T$ and $V$ but not on the logits.
It draws $\varepsilon\sim\mathcal{D}$ and returns $\arg\max_i(z_i+\varepsilon_i)$ under a fixed tie rule.
\end{definition}

\begin{theorem}
\label{thm:impossible}
Let $V\geq 3$ and $1/V<p<1$.
No noise-and-argmax sampler outputs $\pi_p$ for every $z\in\mathbb{R}^V$.
It cannot even match the support $N_p(z)$.
\end{theorem}

\begin{proof}
Couple two inputs through the same noise draw.
If token $i$ loses at $z$ and only another token's logit increases, $i$ still loses, so $\Pr[i]$ can only decrease when a rival's logit rises.
In an additive random-utility model the same perturbation couples the two choices. This monotonicity is related to the regularity condition studied by Caliari and Petri~\cite{caliari2025}.
Top-p violates it.
Take $p=0.6$ and $z=(0,-0.7,-2)$: the first token has mass $0.613$, so token $2$ is outside the nucleus.
Raise the third logit to $-0.75$: the first token's mass drops to $0.508$, token $2$ enters the nucleus, and $\pi_p(2)$ becomes $0.332$.
For general $V\geq3$ and $1/V<p<1$, take unnormalized weights $(1,a,b_3,\dots,b_V)$ with $(1/p-1)/(V-1)<a<\min(1,1/p-1)$; with all $b_j$ near $0$ the first token alone has mass above $p$, and with all $b_j$ near $a$ its mass is below $p$ and token $2$ is in the nucleus.
Raising the $b_j$ one at a time, some single rival increase moves token $2$ from excluded to included, which no noise-and-argmax sampler can do (Appendix~\ref{app:proofs} gives the details).
Because the tie rule is fixed, a token that loses a tie keeps losing when a rival rises, so the argument needs no assumption on the noise law.
\end{proof}

Theorem~\ref{thm:impossible} applies to correlated noise and to the $\alpha=0.486$ alternative from the Figure~5 caption of Avitan et al.~\cite{avitan2025}. The limiting regimes are different: $p\leq1/V$ (greedy) and $p=1$ (softmax, which Gumbel noise implements).
An encrypted sampler cannot implement the intermediate regime by perturbing the logits independently of the input and taking their argmax. Section~\ref{sec:fix} instead finds a threshold from the encrypted logits.

\subsection{Does the finite polynomial argmax change the support?}
\label{sec:contract-cutmax}
CutMax returns a normalized vector rather than an exact one-hot vector.
Each of its $R$ rounds maps every entry $y$ to the base $(y-\mu)/(c\sigma)+1$, where $\mu$ and $\sigma$ are the mean and standard deviation of the vector and $c$ is a constant. It then applies $b\mapsto b^{k_t}$, which is strictly increasing for odd $k_t$ (Avitan et al.\ write $p_t$ for the exponent; we write $k_t$ to avoid a clash with the nucleus mass).
With odd powers in exact arithmetic, this composition preserves the order. Decrypting and taking argmax therefore gives the support in Proposition~\ref{prop:support}.
The HE configuration in the paper prints even exponents ($k=[16,4,4,6]$). Even powers order bases by magnitude. The largest base is at least $1$, so the argmax is preserved if no base falls below $-1$.
Using the three printed settings, we observed agreement with noisy argmax in \cv{t4.order.synth} synthetic draws and \cv{t4.order.real} real-logit draws. No synthetic input had a base below $-1$. At \cv{t4.real.base} real positions a base fell below $-1$, but the largest base still had the greatest magnitude.
Using the soft output directly did not recover the missing mass either. The tokens inside the nucleus that exact noisy argmax cannot select received \cv{t4.unreach.mass} on average over the real-logit draws, compared with \cv{t4.unreach.target} for top-p at $p=0.9$ over the same positions.

\subsection{Other private samplers}
\label{sec:contract-others}
Appendix~\ref{app:audit} records the private samplers we found and the distribution each one claims. Among the published algorithms in that audit, only \textsc{BetaCut} disagreed with the claimed law. We also found a deviation in released but unused code and a deliberate departure from categorical sampling.
In the author version of Tyche~\cite{tyche2026}, the random-multiplication variant is described as sharpening the distribution. On three small vectors we measured a TV distance of \cv{tyche.tv.lo} to \cv{tyche.tv.hi} from the categorical law, which the variant does not claim to reproduce.
Our check of CipherGPT's~\cite{ciphergpt2026} public code at revision \texttt{3055ca0b} found a fixed-point off-by-one discrepancy. Under the sampler test's floor normalization, at most $N/4096$ probability mass per draw goes unselected, with $N$ candidate tokens. The audited end-to-end code does not use that sampler.
Hyperion~\cite{hyperion2026} and Rho et al.~\cite{rho2025tsp} target the full softmax. The speculative protocol in POST~\cite{post2025} follows its stated acceptance rule.

\section{Measuring the Gap on Real Models}
\label{sec:method}

The support result in Section~\ref{sec:contract} does not tell us how much probability mass is misplaced on real logits. We measure the difference at individual positions and then compare the text that the operators generate.
We froze the populations, thresholds and decision rules for each protocol with a SHA-256 hash before the output that protocol scores was produced. For extensions, including those prompted by reviews, Appendix~\ref{app:prereg} records what was already known when the protocols were frozen. Each arm passed qualification before scoring.

\subsection{Exact reference implementations}
We evaluate~\eqref{eq:exact} in double precision over the full vocabulary, treating CutMax as exact argmax. Our comparison is a reference that reproduces Transformers' \texttt{TopPLogitsWarper}~\cite{wolf2020transformers}.
Before scoring (Appendix~\ref{app:qual}), we checked the integral against the $1/8$ closed form (error \cv{g0.closed.err}) and exact ties (error \cv{g0.ties.err}). On \cv{g0.mc.n} positions, the probabilities agree with $10^6$-draw Monte Carlo within five standard errors for every token. The largest change on doubling quadrature order is \cv{g0.qorder}.
The top-p reference and the Transformers code keep the same tokens in \cv{g0.hf.eq} checks. We compare the generation samplers against their exact laws in \cv{g0.procv.n} chi-square tests (minimum $p$-value \cv{g0.procv.minp}).

\subsection{Models, data and positions}
For the distribution study we use \cv{m1.n.models} open models from six families: the three models of the original paper (GPT-2, Qwen2.5-0.5B, Mistral-7B~\cite{jiang2023mistral}), OLMo-2-7B~\cite{olmo2025}, and four instruction-tuned models (Qwen2.5-7B-Instruct~\cite{qwen2025}, Phi-3.5-mini-instruct~\cite{abdin2024phi3}, Granite-3.3-8B-Instruct and Mistral-7B-Instruct-v0.3).

We use arXiv abstracts~\cite{cohan2018} and CNN/DailyMail~\cite{hermann2015,nallapati2016} for summarization, WritingPrompts~\cite{fan2018} for fiction, and HumanEval~\cite{chen2021codex} for code. The mathematics tasks draw on GSM8K~\cite{cobbe2021gsm8k} and the MATH-500 subset of MATH~\cite{hendrycks2021math}.

For a prompt, a teacher-forced position predicts the next token in the human reference, up to the first 128 tokens. An on-policy position instead comes from a model generation at $p=0.9$, for up to 128 steps or until the model stops. We score \cv{m1.n.positions} positions (\cv{m1.n.TF.total} teacher-forced and \cv{m1.n.OP.total} on-policy).
Each metric uses the full vocabulary at each scored position. The model's forward pass uses FP32 for GPT-2 and Qwen2.5-0.5B and BF16 otherwise, followed by an FP32 output projection.

\subsection{Metrics}
At each position we sweep $p\in\{0.5,0.8,0.9,0.95,0.99\}$ and $T\in\{0.7,1.0,1.3\}$. We measure total variation (TV) between \textsc{BetaCut} and top-p, the probability of drawing outside the nucleus, and the top-p mass assigned to unreachable tokens ($d_i\geq1$). We also report effective support $\exp(H)$: the size of a uniform distribution with the same entropy.
For context, we measure the TV distance from top-p of the full softmax (the original Gumbel-max baseline) and greedy decoding. To see whether \textsc{BetaCut} resembles a different truncation rule, we compare it with min-p at ratio $e^{-1}$ and with top-$k$.
We average over positions. The prompt-bootstrap 95\% confidence intervals for the pooled per-model means have half-width at most \cv{m1.ci.halfwidth}; the figures omit the intervals.

\subsection{Downstream tasks}
We generate with twelve samplers. The baselines are greedy, softmax at $T=1$ and at a tuned $T=0.95$ (Section~\ref{sec:results-dist}), top-p at $0.9$ and $0.95$, \textsc{BetaCut} at $0.9$ and $0.95$, \textsc{BetaCut} with the Figure~5 caption value $\alpha=0.486$~\cite{avitan2025}, and min-p at $0.1$ and at $e^{-1}$ (the one-logit window with softmax weights, apart from its boundary). The other two arms simulate \textsc{ThreshTop} in plaintext: the schedule used under CKKS and an earlier parameterization whose pass@$k$ stays within \cv{m2.MATH.A1M0.9.pk.maxabs} points of top-p (Section~\ref{sec:fix}).
We apply our sampling code to logits. vLLM~\cite{kwon2023vllm} runs the model in BF16, returns FP32 logits and appends the chosen token.
\emph{Open-ended writing} uses \cv{m2.oe.n} WritingPrompts prompts with three base models; we report distinct-4, the fraction of looping generations, self-BLEU~\cite{zhu2018texygen} and MAUVE~\cite{pillutla2021mauve}.
The generation study uses the base models Qwen2.5-0.5B, Mistral-7B and OLMo-2-7B for writing, the five instruction-tuned models Qwen2.5-7B-Instruct, OLMo-2-7B-Instruct, Phi-3.5-mini-instruct, Granite-3.3-8B-Instruct and Mistral-7B-Instruct-v0.3 for reasoning and summarization, and Qwen2.5-Coder-7B-Instruct, Qwen2.5-7B-Instruct and Granite-3.3-8B-Instruct for code; OLMo-2-7B-Instruct and Qwen2.5-Coder-7B-Instruct appear only in the generation study.
\emph{Reasoning} uses \cv{m2.gsm.n} GSM8K problems with eight samples each and \cv{m2.math.n} MATH-500 problems with four samples each; we report mean accuracy, pass@$k$ and majority-vote accuracy (using published answer aggregation~\cite{wang2023selfconsistency}).
\emph{Code} uses all 164 HumanEval problems with eight samples on three models, with tests run in a network-isolated sandbox.
\emph{Summarization} uses \cv{m2.sum.n} CNN/DailyMail articles with two samples each and report stemmed ROUGE F-scores.
We compare samplers with a paired bootstrap over prompts.

\paragraph{Scope of the data.}
We use public datasets and do not measure sensitive prompts. The support result and the theorem do not depend on the source of the logits, but the measured size of the discrepancy does. Our prompts range from low-entropy code to open-ended stories (Figure~\ref{fig:heatmap}); we did not measure long contexts or other languages.

\section{Results: What the Printed Sampler Does}
\label{sec:results}

\subsection{The output distribution}
\label{sec:results-dist}
\begin{figure}[t]
\centering
\includegraphics[width=\linewidth]{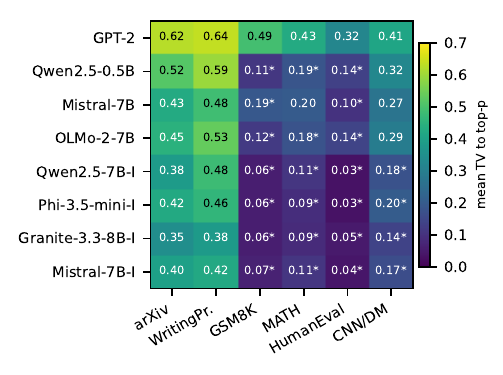}
\caption{Mean TV distance between \textsc{BetaCut} and top-p ($p=0.9$, $T=1$, teacher-forced positions; each cell averages \cv{m1.cells.TF.n.lo} to \cv{m1.cells.TF.n.hi} positions). A star marks cells where \textsc{BetaCut} is closer to top-p than plain softmax sampling is in a majority of positions. The gap is largest on open-ended text and smallest on code.}
\Description{Heatmap with eight models as rows and six datasets as columns.}
\label{fig:heatmap}
\end{figure}

Figure~\ref{fig:heatmap} reports the mean TV distance between \textsc{BetaCut} and top-p at $p=0.9$ and $T=1$ for each model and dataset. Pooling the six datasets within each model, the means range from \cv{m1.tv.TF.lo} to \cv{m1.tv.TF.hi} over teacher-forced positions and from \cv{m1.tv.OP.lo} to \cv{m1.tv.OP.hi} over on-policy positions.
On teacher-forced positions, \cv{m1.gen.count} of the \cv{m1.n.models} model means are at least $0.20$. Granite-3.3-8B-Instruct is just below, at \cv{m1.tv.TF.granite}.
Only \cv{m1.e1.below} of the \cv{m1.e1.cells} model, dataset and position-type cells at $p\in\{0.9,0.95\}$ have a mean distance below $0.05$.

The printed sampler concentrates probability on the first token even when it can select others. Pooling teacher-forced positions within a model, at $p=0.9$ and $T=1$ its mean effective support $\exp(H)$ ranges from \cv{m1.eff.TF.lo} to \cv{m1.eff.TF.hi} tokens; for top-p the range is \cv{m1.efftopp.TF.lo} to \cv{m1.efftopp.TF.hi}.
At $p=0.9$, $\alpha$ is about $21.9$ and the noise concentrates near $1$. Depending on the model, at \cv{m1.p099.lo} to \cv{m1.p099.hi} of teacher-forced positions the probability of selecting the most likely token is at least $0.99$. At \cv{m1.unr.TF.lo} to \cv{m1.unr.TF.hi} of teacher-forced positions, part of the nucleus is out of reach because it extends beyond the one-logit window.

The gap is largest where the nucleus spans many tokens. Across teacher-forced and on-policy cells, mean TV is \cv{m1.ds.ARX.tv.lo}--\cv{m1.ds.ARX.tv.hi} on arXiv abstracts and \cv{m1.ds.WP.tv.lo}--\cv{m1.ds.WP.tv.hi} on WritingPrompts. On HumanEval, where instruction-tuned models often assign most probability to one token, the range is \cv{m1.ds.CODE.tv.lo}--\cv{m1.ds.CODE.tv.hi}.
In \cv{m1.cells.closer} of the \cv{m1.cells.n} cells, mostly reasoning, code and summarization with instruction-tuned models, \textsc{BetaCut} is closer to top-p than the full softmax at a majority of positions. Greedy decoding coincides with top-p when the nucleus has one token. The TV distance from the full softmax, by contrast, is the excluded mass, at most $1-p$.

\begin{figure}[t]
\centering
\includegraphics[width=\linewidth]{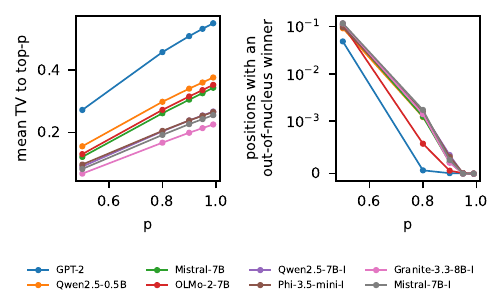}
\caption{Left: mean TV distance from top-p as a function of $p$ ($T=1$, teacher-forced, pooled per model). Right: fraction of positions where \textsc{BetaCut} can select a token outside the nucleus (axis linear below $10^{-3}$, so zero lies at the bottom). Model names ending in -I are instruction-tuned.}
\Description{Two line plots, one line per model.}
\label{fig:vsp}
\end{figure}

At smaller $p$, the error can go the other way. The nucleus shrinks but the one-logit window does not (Figure~\ref{fig:vsp}). At $p=0.5$, \cv{m1.oon05.TF.lo} to \cv{m1.oon05.TF.hi} of teacher-forced positions admit an out-of-nucleus winner.
Using $\alpha=0.486$ from the Figure~5 caption of Avitan et al.~\cite{avitan2025} flattens the noise and yields distances of \cv{m1.cap.tv.lo} to \cv{m1.cap.tv.hi}; it does not remove the discrepancy. Higher temperatures enlarge it (\cv{m1.tvT1.3.lo}--\cv{m1.tvT1.3.hi} at $T=1.3$ versus \cv{m1.tvT0.7.lo}--\cv{m1.tvT0.7.hi} at $T=0.7$).
Nor does \textsc{BetaCut} recover min-p at ratio $e^{-1}$. Despite nearly identical support, its mean distance from min-p is \cv{m1.minpe.TF.lo} to \cv{m1.minpe.TF.hi}: it assigns different weights within the window.

\paragraph{Softmax without a threshold search.}
On these positions, lowering the softmax temperature put the distribution closer to top-p than \textsc{BetaCut} was. The comparator needs one softmax and one inverse-transform step, without a threshold search.
In a pre-registered check over \cv{ext1.n} full-vocabulary positions, the best pooled temperatures were $T=\cv{ext1.T.0.9}$ at $p=0.9$ (mean TV \cv{ext1.tv.0.9}) and $T=\cv{ext1.T.0.95}$ at $p=0.95$ (mean TV \cv{ext1.tv.0.95}). This went against our hypothesis that temperature alone would not approximate top-p closely.
We later selected the temperature on prompts with even identifiers and evaluated it on the remaining prompts. The fit gave $T=\cv{ho.T.0.9}$; mean held-out TV was \cv{ho.tv.0.9}, versus \cv{ho.bc.0.9} for \textsc{BetaCut} on the same positions. Separate per-model fits gave temperatures from \cv{ext1.Tm.lo} to \cv{ext1.Tm.hi} and mean distances from \cv{ext1.tvm.lo} to \cv{ext1.tvm.hi}. Tuning depends on the model and $p$, and softmax still assigns probability outside the nucleus.

\subsection{What an out-of-nucleus count misses}
We reproduced the evaluation design of Avitan et al.~\cite{avitan2025}: the first-token logits after each of 100 arXiv abstracts on the three models from that work, at $p=0.9$. By contrast, the arXiv cells in Figure~\ref{fig:heatmap} use positions inside the reference summaries.
On these first-token positions the one-logit window is entirely inside the nucleus for each prompt and model. The expected violation count in 100{,}000 draws is therefore zero, consistent with their report.
On the same prompts the mean TV distances are \cv{pc.tv.gpt2} for GPT-2, \cv{pc.tv.qwen05} for Qwen2.5-0.5B, and \cv{pc.tv.mistral7} for Mistral-7B. A fresh set of 100 abstracts gives \cv{pc.fresh.tv.gpt2}, \cv{pc.fresh.tv.qwen05} and \cv{pc.fresh.tv.mistral7}, again with zero violations.
A sampler that omits most of the nucleus can pass this test. Counting forbidden draws and measuring unreachable mass diagnose different errors; neither replaces a comparison of distributions.

\subsection{Effect on generated text}
\label{sec:results-down}
\begin{figure*}[t]
\centering
\includegraphics[width=\textwidth]{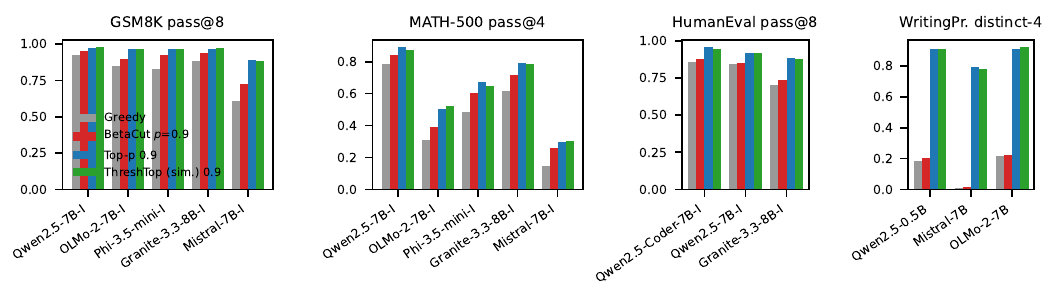}
\caption{Downstream effect at $p=0.9$, $T=1$. Reasoning and code: share of problems solved by at least one of $k$ samples ($k=8$ for GSM8K and HumanEval, $k=4$ for MATH-500; 500, 200 and 164 problems). Writing: distinct 4-grams over 500 generations. \textsc{ThreshTop} is the plaintext simulation of the circuit we run under CKKS.}
\Description{Grouped bar charts for four tasks.}
\label{fig:down}
\end{figure*}

Figure~\ref{fig:down} summarizes the generation results. Appendix~\ref{app:down} gives reasoning and code results by model, and Appendix~\ref{app:allarms} gives the complete task comparisons with confidence intervals paired over prompts.

\paragraph{Open-ended writing.}
On the three writing models, \textsc{BetaCut} generates less varied continuations than top-p.
On Mistral-7B its generations have a distinct-4 of \cv{oe.mistral7.ALG0.9.d4}, against \cv{oe.mistral7.GREEDY.d4} for greedy decoding and \cv{oe.mistral7.TOPP0.9.d4} for top-p, and \cv{oe.mistral7.ALG0.9.loop} of them end in a loop (greedy \cv{oe.mistral7.GREEDY.loop}, top-p \cv{oe.mistral7.TOPP0.9.loop}).
With the dataset's literal prompt format, the same pattern holds for Qwen2.5-0.5B (distinct-4 \cv{oe.qwen05.ALG0.9.d4} against \cv{oe.qwen05.TOPP0.9.d4}) and OLMo-2-7B (\cv{oe.olmo7.ALG0.9.d4} against \cv{oe.olmo7.TOPP0.9.d4}), and MAUVE against human stories falls from \cv{oe.olmo7.TOPP0.9.mauve} to \cv{oe.olmo7.ALG0.9.mauve} on OLMo-2-7B.
With the literal prompt format of this dataset, greedy decoding on Mistral-7B mostly emits blank lines, and \textsc{BetaCut} inherits that failure.
With an instruction-style template (``Write a short story based on the following prompt''), greedy decoding no longer emits blank lines. But the diversity difference persists: on Mistral-7B, distinct-4 is \cv{fmt.mistral7.ALG0.9.d4} for \textsc{BetaCut}, \cv{fmt.mistral7.GREEDY.d4} for greedy and \cv{fmt.mistral7.TOPP0.9.d4} for top-p. We pre-registered the instruction-template check after observing the blank lines. It finds a diversity gap on \cv{fmt.h1.n} of 3 models (Appendix~\ref{app:allarms}).

\paragraph{Reasoning and code.}
Drawing several samples helps less with \textsc{BetaCut} than with top-p on the reasoning and code benchmarks.
Its pass@$k$ is below that of top-p, with a 95\% confidence interval excluding zero, for \cv{m2.GSM.h2.n} of 5 models on GSM8K, \cv{m2.MATH.h2.n} of 5 on MATH-500 and \cv{m2.CODE.h2.n} of 3 on HumanEval; over all models, the point estimates of the drop are \cv{m2.GSM.pkdrop.lo} to \cv{m2.GSM.pkdrop.hi}, \cv{m2.MATH.pkdrop.lo} to \cv{m2.MATH.pkdrop.hi} and \cv{m2.CODE.pkdrop.lo} to \cv{m2.CODE.pkdrop.hi} points.
Majority voting over the samples also loses accuracy on GSM8K for \cv{m2.GSM.majdrop.n} of 5 models (by \cv{m2.GSM.majdrop.lo} to \cv{m2.GSM.majdrop.hi} points), because the samples rarely disagree: \textsc{BetaCut} produces \cv{m2.GSM.mistral7i.ALG0.9.nd} distinct answers per problem on Mistral-7B-Instruct, against \cv{m2.GSM.mistral7i.TOPP0.9.nd} for top-p.
Single-sample accuracy shows no consistent decrease. On GSM8K, the change is \cv{m2.GSM.accdiff.lo} to \cv{m2.GSM.accdiff.hi} points. Across \cv{ci.acc.alg.n} model-and-task pairs, \cv{ci.acc.alg.below} paired confidence intervals are below zero and \cv{ci.acc.alg.above} are above it. The more consistent loss is in what repeated draws buy: diversity, pass@$k$ and self-consistency.

\paragraph{Which tokens matter, and how much?}
\textsc{BetaCut} changes both the set of reachable tokens and their relative probabilities. To distinguish these changes, we pre-registered an arm that keeps the one-logit window but uses the original softmax weights within it.
On reasoning and code, this arm is closer to top-p than to \textsc{BetaCut} in pass@$k$ for \cv{mpe.rc.closer} model and task pairs (on GSM8K with Mistral-7B-Instruct, \cv{mpe.gsm.mi} against \cv{mpe.gsm.mi.topp} for top-p and \cv{mpe.gsm.mi.alg} for \textsc{BetaCut}), so there the near-greedy weights cause most of the loss.
On open-ended writing it stays closer to \textsc{BetaCut} than to top-p for \cv{mpe.oe.closerbc} models (distinct-4 \cv{mpe.oe.mistral7} on Mistral-7B), so there the one-logit support alone already removes most of the diversity.

\paragraph{Summarization.}
On CNN/DailyMail the two samplers reach similar ROUGE-L (\textsc{BetaCut} minus top-p: \cv{m2.SUM.rl.lo} to \cv{m2.SUM.rl.hi}), while the two summaries drawn per article are less diverse under \textsc{BetaCut} (distinct-4 \cv{m2.SUM.d4alg.lo}--\cv{m2.SUM.d4alg.hi} against \cv{m2.SUM.d4topp.lo}--\cv{m2.SUM.d4topp.hi}).

\paragraph{\textsc{ThreshTop} in plaintext.}
The simulation generally stays close to top-p. Point estimates and statistical evidence of equivalence are different here.
Its pass@$k$ differs from top-p by at most \cv{m2.GSM.A1CK0.9.pk.maxabs} points on GSM8K, \cv{m2.MATH.A1CK0.9.pk.maxabs} on MATH-500 and \cv{m2.CODE.A1CK0.9.pk.maxabs} on HumanEval; its distinct-4 on writing differs by at most \cv{m2.OE.A1CK0.9.d4diff.maxabs}, and its ROUGE-L by at most \cv{m2.SUM.A1CK0.9.rl.maxabs}.
Our pre-registered equivalence margin of three points is met with confidence for \cv{m2.GSM.A1CK0.9.ciwithin} of 5 models on GSM8K; on the smaller MATH-500 and HumanEval sets the confidence intervals are wider than the margin for most models, so equivalence there is not established across models, although every point estimate lies inside it.
The largest deviations occur for Phi-3.5-mini, whose logits leave the public range our circuit assumes in \cv{a1ck.phi.viol} of the vectors we checked; a deployment must set this range per model.

\paragraph{Softmax at a tuned temperature.}
The held-out temperature of Section~\ref{sec:results-dist}, $T=\cv{ho.T.0.9}$, also behaves like top-p in generation on reasoning and code: its pass@$k$ differs from top-p by at most \cv{st.GSM.pk.maxabs} points on GSM8K, \cv{st.MATH.pk.maxabs} on MATH-500 and \cv{st.CODE.pk.maxabs} on HumanEval, and equivalence within three points is established for \cv{st.GSM.ciwithin} of 5 models on GSM8K.
It differs where the tail matters: its stories are more diverse than those of top-p (distinct-4 \cv{st.OE.mistral7.d4} on Mistral-7B against \cv{oe.mistral7.TOPP0.9.d4}), and its ROUGE-L is slightly lower (by \cv{st.SUM.rl.lo} to \cv{st.SUM.rl.hi}).
Tuned softmax is the cheaper option when keeping probability in the tail is acceptable. It does not supply the nucleus.

\section{An Encrypted Threshold Sampler for Top-p}
\label{sec:fix}

Top-p uses a cutoff that depends on the logits. We compute that cutoff under encryption rather than asking noise to stand in for it. This section describes the circuit, the margins needed for its decisions to agree with exact arithmetic, and the cost of running it in CKKS.

\subsection{Design}
Let $\theta^\ast$ be the logit of the last token in the nucleus.
Then the mass $S(\theta)=\sum_i q_i\,\mathbb{1}[z_i\geq\theta]$ is non-increasing in $\theta$, and $S(\theta)\geq p$ if and only if $\theta\leq\theta^\ast$.
Instead of sorting, we binary-search for the largest feasible threshold. Each round compares the slots against one scalar, weights the comparison results and sums them. This uses the same packed comparison pattern as the step in HE inverse-transform sampling~\cite{hyperion2026,rho2025tsp}, without a data-dependent branch.
\textsc{ThreshTop} uses the following stages.
\begin{enumerate}
\item \emph{Maximum.} Find $\hat m$ with $|\hat m-z_{\max}|\leq\delta$ by the same kind of search on the condition ``at least one $z_i\geq\tau$''. Unlike CutMax, this keeps every intermediate value bounded.
\item \emph{Softmax.} Compute $u=z-\hat m$, $w=\exp(u)$ by a Taylor polynomial and repeated squaring, the sum $W$ by rotations, and $q\approx w/W$ with a rough positive normalizer from Goldschmidt's division iterations (\cv{ck.P.gs_d} squarings); the decisions below do not depend on its accuracy, because they are scale-free.
\item \emph{Threshold.} Run $K$ rounds of binary search over $[-\delta-\ln(V/(1-p)),\,\delta]$, each deciding the sign of $\sum_i \hat q_i\,(h(u_i-\theta)-p)$, where $h$ is a polynomial step function; for any positive scaling of $\hat q$ this sign equals that of the normalized mass above $\theta$ minus $p$.
\item \emph{Mask.} Set $\mu_i=h(u_i-\hat\theta)$.
\item \emph{Sample.} With a plaintext uniform $v$, compute the prefix sums $C$ of $\hat q\odot\mu$ and output $o_i=h(C_i-vM)-h(C_{i-1}-vM)$, where $M=\sum_i\hat q_i\mu_i$. With exact indicators in place of $h$, $o$ would be the one-hot vector of an exact draw from the renormalized masked distribution.
\end{enumerate}
The step $h$ is $(1+\mathrm{sgn})/2$ with the composite sign polynomials of Cheon et al.~\cite{cheon2020comp}.
The randomness is the single uniform $v$, as in prior HE samplers.

\subsection{What the circuit guarantees}
The nucleus can change abruptly when the mass above a boundary crosses $p$. A polynomial is continuous, so we do not expect the approximate circuit to resolve arbitrarily close cases. We give sufficient conditions for the decisions to agree with the exact search and measure how often the recorded decisions meet them.

Write $P=f^{2}\circ g^{d}$ for a composite sign polynomial and $h=(1+P)/2$ for the step built from it.
Both $f$ and $g$ are odd; $f$ is increasing on $[-1,1]$ with $f(1)=1$.
We write $g(x)=x\,c(x^2)$ with a cubic $c$; the minimum of $c$ on $[0,1]$ is at least $0.74$ (at $y=1$; its interior local minimum is about $1.05$), so $g>0$ on $(0,1]$, and evaluating $g$ on $2\times10^{6}$ equally spaced points with the Lipschitz bound $|g'|\leq 267$ on $[0,1]$ shows $g\leq 0.9999$ there.
Thus $g$ maps $(0,1]$ into $(0,1)$.
Hence $P$ maps $(0,1]$ into $(0,1]$ and $[-1,0)$ into $[-1,0)$, so in exact arithmetic $h(t)>1/2$ if and only if $t>0$ for every input scaled into $[-1,1]$.
This sign preservation is what makes a hard mask meaningful; a step that is only close to the indicator outside a band would not suffice.

\begin{proposition}[Conditional correctness]
\label{thm:contract}
Assume that (i) every step is sign-preserving as above and satisfies $|h(t)-\mathbb{1}[t\geq0]|\leq\eta$ for $|t|\geq\epsilon_t$; (ii) the computed probabilities are $\hat q_i=c\,q_i(1+\rho_i)$ for some $c>0$ with $|\rho_i|\leq\rho$; and (iii) each computed value differs from its exact-arithmetic counterpart by at most $\xi$, measured in the units in which it enters a comparison; and (iv) the scalar decision step satisfies (i) with band $\epsilon_D$ in the units of its input, which is $D_j=\kappa\,(\hat S(\theta_j)-p)$ with the computed normalized mass $\hat S$ and the computed total $\kappa=\sum_i\hat q_i>0$.
Let $\theta_1,\dots,\theta_K$ be the thresholds that an exact binary search tests, let $\beta=\epsilon_t+\xi+(\eta+\xi)W_0$, where the three terms are in the scaled units of the comparison (the input of the step) and $W_0$ is the width of the initial search interval in those units, and let $\gamma_j$ be the true mass of the tokens within $\beta$ of $\theta_j$ plus $\eta+2\rho/(1-\rho)+\xi$.
If $\kappa(|S(\theta_j)-p|-\gamma_j)>\epsilon_D$ for every $j$, then every search decision equals the exact one, the tested thresholds stay within $(\eta+\xi)W_0$ of those of the exact search, and the hard mask $\{i:\mu_i\geq1/2\}$ equals the threshold nucleus $\{i:u_i\geq\theta^\ast\}$ except for tokens within $\Delta+\beta$ of $\theta^\ast$, where $\Delta$ is the final grid cell.
If, in addition, no prefix sum $C_j$ lies within $\epsilon_s+\xi$ of $vM$, where $\epsilon_s$ is the band of the sampler step in mass units, each output slot is within $2\eta+2\xi$ of the one-hot vector of the token that exact inverse-transform sampling selects from the masked distribution with the same $v$.
\end{proposition}

Appendix~\ref{app:proofs} proves the proposition. At a threshold with too little margin, the decision can go either way. The search still yields a threshold set. Near a boundary a mass discrepancy as small as $\gamma_j$ can change the distribution substantially in TV, so correct-looking decisions away from the boundary are not an unconditional guarantee.
For sampling, masked-out tokens contribute little to the prefix sums. The sums cluster around roughly $|\mathrm{mask}|+1$ values. The failure probability for a uniform $v$ is roughly bounded by $2(|\mathrm{mask}|+1)(\epsilon_s+\xi)/M$ when those contributions are negligible; Appendix~\ref{app:proofs} gives the bound with their contribution included.
To check the condition on the recorded runs, we use the initial width of each search in scaled units for $W_0$ and reconstruct $D_j$ from the decrypted decision inputs. With $\eta$ set to \cv{p61.eta}, the threshold step's band $\epsilon_t$ is \cv{p61.eps.srch} logits (its scaled band times $B$). Across positions, the observed relative probability error ranges from \cv{p61.rho.lo} to \cv{p61.rho.hi}. We take $\xi$ from the deviation from the noise-free simulation.
The total $\kappa$ stayed within \cv{v3.kappa.dev} of $1$ at each position. In the \cv{v3.c1.n} threshold decisions, $|D_j|$ exceeded $\epsilon_D$. At the \cv{ck.completed} completed positions, \cv{p61.srch.ok} threshold decisions and \cv{p61.max.ok} maximum decisions met the full margin condition. The \cv{p61.fail.total} remaining decisions (\cv{p61.srch.fail} threshold, \cv{p61.max.fail} maximum) also agreed with exact arithmetic (\cv{ck.ph.dec.max} and \cv{ck.ph.dec.srch}). The decrypted decisions were within \cv{p61.bitdev} of $0$ or $1$, within the allowed drift.
In noise-free simulation on \cv{ops.n} more positions, \cv{p61.mim.ok} threshold decisions met the condition, and these agreed with the exact decisions. Among the \cv{p61.mim.fail} that did not meet it, \cv{p61.mim.mis} went the other way. The threshold rule retains a boundary tie group in full; Transformers may retain only part of it.

\subsection{Circuit and numerical safety}
\label{sec:fix-circuit}
Table~\ref{tab:stages} lists the stages as we run them in CKKS.
The maximum search runs \cv{ck.P.R_M} rounds over a public logit range $[\cv{ck.P.X_lo},\cv{ck.P.X_hi}]$ and stops within $\delta=\cv{ck.P.delta}$ of the true maximum; the threshold search runs $K=\cv{ck.P.K}$ rounds.
Each round compares all slots with one tested value using the composite sign polynomial $f^{2}\circ g^{d}$ of Cheon et al.~\cite{cheon2020comp}, sums the result with rotations, and decides the scalar condition with a second sign evaluation on the sum.
Only the decided bit enters the next round, so the search state is always a sum of cleaned bits times public constants.
A public bound on the maximum logit would remove the maximum search, which takes about a third of the mask time, but the bound would have to be within $\delta$ of the true maximum for every input; we did not evaluate this option.

\begin{table}[t]
\caption{\textsc{ThreshTop} stages in CKKS (one ciphertext, \cv{ck.vocab} tokens). Vector bootstraps refresh the full ciphertext; scalar ones refresh a replicated value; ``iter.'' marks two-iteration bootstrapping. Times are means over the \cv{ck.completed} completed positions.}
\label{tab:stages}
\small
\setlength{\tabcolsep}{1.5pt}
\begin{tabular}{@{}lllr@{}}
\toprule
Stage & Polynomials & Bootstraps (vector / scalar / iter.) & Time (s) \\
\midrule
Maximum & $g^{\cv{ck.P.dg_M}}$, $g^{\cv{ck.P.dg_D}}$, \cv{ck.P.R_M} rounds & \cv{ck.b.max.vec} / \cv{ck.b.max.small} / \cv{ck.b.max.meta_small} & \cv{ck.st.max} \\
Softmax & exp, Goldschmidt & 0 / \cv{ck.b.gs.small} / \cv{ck.b.gs.meta_small} & \cv{ck.softmax.s} \\
Threshold & $g^{\cv{ck.P.dg}}$, $g^{\cv{ck.P.dg_D}}$, \cv{ck.P.K} rounds & \cv{ck.b.srch.vec} / \cv{ck.b.srch.small} / \cv{ck.b.theta.meta_small} & \cv{ck.st.search} \\
Mask & $g^{\cv{ck.P.dg}}$ & \cv{ck.b.mask.vec} / 0 / 0 & \cv{ck.st.mask} \\
Prefix sums & rotations & 0 / 0 / 2 & \cv{ck.setup.s} \\
Each sample & $g^{\cv{ck.P.dg_s}}$ & 1 / 0 / 0 & \cv{ck.draw.s} \\
\bottomrule
\end{tabular}
\end{table}

Our first port used CutMax for the maximum. It failed at decryption: bootstrapping values scaled far outside $[-1,1]$ amplified the error.
In the reported circuit, the values passed to bootstrapping stay inside $[-1,1]$. The maximum search keeps state as a sum of cleaned decision bits. The threshold search uses the scale-free sum $\sum_i\hat q_i(\mu_i-p)$ and leaves unnormalized weights unbootstrapped. With sparse encapsulated secrets, the largest measured bootstrap error on 32{,}768-slot vectors fell from $\cv{ck.bench.B1.err1}$ (uniform ternary secrets) to $\cv{ck.bench.B3.err1}$. We reserve two-iteration bootstrapping for precision-critical scalars, apply at least one $f$ iteration after the last bootstrap of a sign evaluation, and decrypt with at least three levels left.

\subsection{Correctness in plaintext simulation}
\label{sec:fix-sim}
We first simulated the same sequence of polynomials and iterations in plaintext. This is the reference for the stage-by-stage comparison with CKKS (Section~\ref{sec:fix-ckks}).
On unscored Mistral-7B positions at $p=0.9$, the simulated mask was within TV $0.01$ of top-p on \cv{ops.tvok} of \cv{ops.n} positions (largest distance \cv{ops.maxtv}) and recovered the exact nucleus on \cv{ops.exact}.
Of \cv{ops.draws} draws, \cv{ops.inH} were inside the nucleus. The other two came from \cv{ops.oon.sym1} positions whose mask included one token below the boundary. In \cv{ops.inex.super} of the \cv{ops.inex.n} inexact masks the error was the inclusion of boundary tokens.
Simulating five-ciphertext packing for Qwen's full 151{,}936-token vocabulary, we obtained a mask within TV $0.01$ of top-p at \cv{ops152.tvok} of \cv{ops152.n} positions and an exact mask at \cv{ops152.exact} (largest distance \cv{ops152.maxtv}). Section~\ref{sec:results-down} reports generation with the simulated sampler.

\subsection{End-to-end CKKS}
\label{sec:fix-ckks}
We implement \textsc{ThreshTop} in OpenFHE~\cite{openfhe2022}, at ring dimension $2^{17}$ with 32{,}768 slots. OpenFHE accepts these parameters at its 128-bit classical security setting. The parameter table for that setting does not assume our sparse secrets (Appendix~\ref{app:ckksparams}).
The scored run uses the first \cv{ck.n.pos} positions in a seeded permutation of 300 teacher-forced Mistral-7B positions: the first two of 50 prompts each from arXiv abstracts, GSM8K and WritingPrompts. At each, we put the model's \cv{ck.vocab} logits in one ciphertext and use $p=0.9$ with \cv{ck.n.v} uniforms. The other 280 positions provide the simulation set, controls and stress inputs.
We froze the acceptance criterion before the run. Four controls, two synthetic and two real, agreed with the plaintext simulation at each stage within the frozen tolerances. On the scored positions the largest deviations from the simulation were \cv{ck.ph.err.mask} on the mask and \cv{ck.ph.err.onehot} on the output.

\cv{ck.completed} of \cv{ck.n.pos} positions completed (Wilson 95\% confidence interval \cv{ck.wilson}; Table~\ref{tab:ckks}). Over the decrypted hard mask $\{i:\mu_i\geq1/2\}$, the renormalized softmax was within TV $0.01$ of top-p on each completed position (largest \cv{ck.tv.max}). The mask matched the nucleus on \cv{ck.mask.exact} of \cv{ck.completed}; the two others added boundary tokens.
The actual sampling weights are the renormalized $\hat q\odot\mu$. Their law was within TV \cv{ck.ph.tvsoft} of top-p on the completed positions. The \cv{ck.draws} decrypted samples were inside the nucleus and near-one-hot: the largest slot was at least $0.99$ and the sum of the remaining slots at most $0.01$. In \cv{ck.agree} draws, exact top-p with the same uniform chose the same token. The shared-uniform disagreement probability upper-bounds TV by the coupling inequality; the observed fraction estimates that probability rather than giving a deterministic bound on the emitted law.
On the remaining position OpenFHE rejected decryption for low precision. It did so again in two reruns, including one with two extra levels. Its logit range was \cv{ck.p16.range} and entropy \cv{ck.p16.ent} nats, compared with \cv{ck.rng.lo}--\cv{ck.rng.hi} and \cv{ck.ent.lo}--\cv{ck.ent.hi} for the completed positions.
The trace showed that the \cv{r31.idx}th threshold round tested a value just \cv{r31.dist} logits below the maximum. In its nearly linear range the vector sign polynomial amplified bootstrapping error, including error in the imaginary component of the slots. The scalar sign polynomial diverged and the mask shrank to \cv{r31.masksize} tokens. The exact margin was \cv{r31.margin}; the problem was arithmetic error outside assumption (iii), not an ambiguous exact decision.
We repaired this position by projecting the bootstrapped ciphertext onto its real part, $(c+\bar c)/2$. This adds a key switch per bootstrap. For 32 samples the repaired schedule uses \cv{r31.c2.proj} bootstraps, compared with \cv{ck.boots} originally, because it refreshes twelve more scalars. The repaired run returned the exact nucleus and \cv{r31.c2.inH} in-nucleus samples in \cv{r31.c2.wall} minutes. It does not change the frozen result of \cv{ck.completed} of \cv{ck.n.pos}. Section~\ref{sec:discussion} explains what a retry can reveal.

\begin{table}[t]
\caption{End-to-end CKKS results at $p=0.9$ on real Mistral-7B logits (one ciphertext of 32{,}768 slots, 32 CPU threads). Times are means per position.}
\label{tab:ckks}
\small
\begin{tabular}{@{}lr@{}}
\toprule
Positions completed & \cv{ck.completed} of \cv{ck.n.pos} \\
Hard mask within TV $0.01$ of the nucleus & \cv{ck.tv.ok} of \cv{ck.completed} \\
Hard mask equal to the nucleus & \cv{ck.mask.exact} of \cv{ck.completed} \\
Threshold-search decisions equal to exact arithmetic & \cv{ck.ph.dec.srch} \\
Maximum-search decisions equal to exact arithmetic & \cv{ck.ph.dec.max} \\
Samples inside the nucleus & \cv{ck.inH} of \cv{ck.draws} \\
Mask (maximum, softmax, threshold, mask; min) & \cv{ck.mask.min} \\
\quad maximum search / threshold search (min) & \cv{ck.max.min} / \cv{ck.search.min} \\
One additional sample (s) & \cv{ck.draw.s} \\
Bootstraps (first sample / all \cv{ck.n.v} samples) & \cv{ck.boots.first} / \cv{ck.boots} \\
Peak memory (GB) & \cv{ck.rss} \\
\bottomrule
\end{tabular}
\end{table}

\paragraph{Cost.}
A position took \cv{ck.wall.min} minutes on a CPU, including \cv{ck.n.v} draws. Building the mask took \cv{ck.mask.min} minutes, mostly for the two searches. With the mask and prefix sums already available, a further draw at the same position costs \cv{ck.draw.s} seconds. An autoregressive step needs a new mask, so first-sample cost is the per-token cost.
Our softmax-only comparator follows Hyperion and Rho et al.~\cite{hyperion2026,rho2025tsp}; it uses our circuit's maximum search and replaces the threshold search with a mask of ones. On the first scored position, on the same server and under the same load, the softmax first sample took \cv{so.first} seconds versus \cv{so.a1.first} for \textsc{ThreshTop}: a ratio of \cv{so.ratio.first} (\cv{so.iso.ratio} when run separately) for the first sample and \cv{so.ratio.32} for 32 samples. Subsequent draws take \cv{so.draw} seconds in either circuit.
The decrypted softmax-only law was within TV \cv{so.tv} of the softmax. The same uniform chose the same token as exact softmax (\cv{so.agree} here and \cv{so.other.agree} across \cv{so.n.other} positions on the second server), but only \cv{so.inH} draws were inside the nucleus.
Our CKKS implementation of the printed \textsc{BetaCut} completed an unscored control in \cv{ck.alg3.he.s} seconds with the paper's HE settings. It is faster and samples a different law.
A bitonic sort needs \cv{ck.bitonic.layers} compare-exchange layers. Layers took \cv{ck.bitonic.layer.s} seconds without a payload refresh and \cv{ck.bitonic.layerref.s} seconds with the amortized refresh. Extrapolating gives \cv{ck.bitonic.lo} to \cv{ck.bitonic.hi} seconds for sorting alone (\cv{ck.bitonic.ratio.lo} to \cv{ck.bitonic.ratio.hi} times our first-sample cost), excluding the subsequent prefix sum and draw. This is not an end-to-end sorting measurement.
Rho et al.~\cite{rho2025tsp} note the cost of threshold methods. Our results show that a search can run on a full vocabulary at one decoding position, not that it is fast enough for interactive use.

\paragraph{Held-out positions.}
Because the repair was designed after the failure, we tested the sparse-secret circuit on \cv{e8.n} unused Mistral-7B positions (ten each from arXiv abstracts, GSM8K and WritingPrompts), with the same acceptance criterion.
\cv{e8.done} positions completed (Wilson 95\% confidence interval \cv{e8.wil}). The softmax renormalized over each hard mask was within TV $0.01$ of top-p (largest \cv{e8.tvmax}); \cv{e8.exact} masks matched the nucleus exactly. The \cv{e8.draws} samples were clean and inside the nucleus (interval \cv{e8.cleanwil}); \cv{e8.agree} matched the same-uniform exact draw. The search decisions matched exact arithmetic. A position took \cv{e8.wall.min} minutes.
With uniform secrets on the first \cv{e8u.n} positions, \cv{e8u.done} completed, hard-mask TV was at most \cv{e8u.tvmax}, and \cv{e8u.clean} samples were clean and inside the nucleus. Of these, \cv{e8u.agree} matched exact top-p. There was no corrupted draw. The original weight tolerance was exceeded for \cv{e8u.wfail} tokens; the amended tolerance was not exceeded.

\paragraph{A larger vocabulary and stress inputs.}
Appendix~\ref{app:ckksmore} reports two further pre-registered sets.
With the real-part projection, all \cv{k152.c2.done} positions of the 151{,}936-token Qwen vocabulary (five ciphertexts) completed with every sample inside the nucleus, at about \cv{k152.wall.h} hours per position.
All \cv{st.alldone} stress positions (other temperatures and nucleus masses, a boundary mass within $10^{-4}$ of $p$, a tie group at the boundary, logits at the range edges, and uniforms placed next to prefix boundaries) completed without any search decision differing from exact arithmetic.

\paragraph{Uniform ternary secrets.}
We repeated the scored run with the secret distribution assumed by the security guidelines (Appendix~\ref{app:ckksparams}). Uniform ternary secrets leave fewer levels after bootstrapping and add more noise. This circuit uses real-part projection and a refresh inside the exponential.
The unscored control missed the frozen tolerance on the unnormalized weights for \cv{ut.g0.fail} of \cv{ut.g0.of} tokens. Before scoring, we amended the tolerance using the bootstrap noise budget; we report both thresholds.
The run met the acceptance criterion. \cv{ut.completed} of \cv{ut.n} positions completed, including the one that failed with sparse secrets. The hard masks were within TV $0.01$ (largest \cv{ut.tvmax}) of top-p and exact on \cv{ut.exact} positions. Of \cv{ut.draws} draws, \cv{ut.inH} were clean and inside the nucleus and \cv{ut.agree} matched the same-uniform exact top-p draw.
The remaining \cv{ut.corrupt} draws were corrupted. Their uniforms were within \cv{ut.cd.mg.lo} to \cv{ut.cd.mg.hi} of a prefix sum, whereas the prefix refresh introduced error up to \cv{ut.cd.xi.hi}; the step changed sign repeatedly along near-zero weights. With sparse secrets, the same uniforms gave clean samples. Proposition~\ref{thm:contract} does not guarantee the sample when $vM$ is in that band.
Across positions, \cv{ut.wfail} tokens exceeded the original weight tolerance; the amended tolerance was not exceeded. The larger weight error increases $\gamma_j$. Of the threshold decisions, \cv{v3.ut.cond} met the margin condition and \cv{v3.ut.okmis} of these differed from the exact decision. Of the remaining decisions, \cv{v3.ut.diff} differed and moved only boundary tokens (largest mask TV \cv{ut.tvmax}). The cost was \cv{ut.wall.min} minutes per position, or \cv{ut.ratio.pos} times the sparse-secret runs, and \cv{ut.draw.s} seconds per additional sample.

\subsection{The printed CutMax under CKKS}
\label{sec:fix-cutmax}
We also ran the printed CutMax itself under CKKS. With exponent $k=11$, constant $c=5$ and $R=3$ rounds, intermediate values reached $\cv{ck.cm.mag}$ on a real 32{,}000-token input and decryption failed.
The HE schedule of Avitan et al.~\cite{avitan2025} uses even exponents and is not covered by their convergence argument for odd powers. On our run with this schedule, decryption completed and the result was the argmax of the noisy logits, as in the plaintext checks of Section~\ref{sec:contract-cutmax}.

\section{Related Work}
\label{sec:related}

\paragraph{Decoding under HE and MPC.}
Private transformer systems evaluate model layers under HE~\cite{zimerman2024,rho2025arch,nexus2025} or MPC~\cite{puma2023,nimbus2024,secformer2024,mpcformer2023}. NEXUS~\cite{nexus2025} and CutMax~\cite{avitan2025} compute encrypted argmax. Hyperion~\cite{hyperion2026} instead uses inverse-transform sampling from an approximate softmax and explicitly leaves out top-p and top-k. Rho et al.~\cite{rho2025tsp} also target the softmax; they evaluate in plaintext and point out the cost of threshold comparisons under CKKS. Tyche~\cite{tyche2026} studies TFHE selection for character models. POST~\cite{post2025} uses secure comparisons to implement the acceptance rule for speculative decoding. These systems explain the softmax and argmax comparators; we did not benchmark their original implementations.

EDEN~\cite{eden2025} is a separate preprint that cites Avitan et al., not a version of their work. It proposes estimating a nucleus cutoff from encrypted histogram bins and states bounds for its approximation. It does not report an implementation or evaluation. Our sampler compares the logits directly against a tested threshold and we measure the circuit on encrypted full-vocabulary logits.

\paragraph{Verifiable sampling.}
FlashProve-Next~\cite{song2026flashprove} proves that a token follows a committed sampling rule. Its rule obtains the top-p cutoff without sorting and it compares its output to a floating-point reference using chi-square tests. The prover sees the logits, and the cutoff rule uses quantized integer weights. We also search for a threshold, but the values stay encrypted and approximate. Our guarantee is about which decisions survive that approximation, not about whether a prover followed a committed rule.

\paragraph{Truncation sampling.}
Top-p~\cite{holtzman2020} cuts by cumulative mass; top-k~\cite{fan2018} fixes a token count. Other criteria include local typicality~\cite{meister2023typical}, adaptive or fixed probability cutoffs~\cite{hewitt2022}, and a cutoff relative to the leading token~\cite{nguyen2024minp}. Roush et al.~\cite{roush2026} study the effect of temperature and truncation on long generations. Our question is different: for a fixed rule and an input logit vector, does the implementation return the specified distribution?

\paragraph{Perturbation and random utility.}
Gumbel-max gives the softmax law~\cite{maddison2014}, and Gumbel-top-$k$ extends it to sampling without replacement~\cite{kool2019}. Perturb-and-MAP uses noisy scores for structured sampling~\cite{papandreou2011,hazan2012}. Additive random-utility models satisfy the menu regularity condition~\cite{caliari2025}; Yellott relates Luce's choice rule to Gumbel noise~\cite{yellott1977}. Theorem~\ref{thm:impossible} uses a related monotonicity at fixed menu size: raising a rival's logit cannot make a losing token win under a fixed perturbation, whereas it can bring that token into the nucleus.

\paragraph{Encrypted comparison and sorting.}
We use composite polynomial comparisons~\cite{cheon2019comp,cheon2020comp}. Under CKKS, comparison also enables ranking, order statistics and sorting~\cite{mazzone2025}. Sorting the vocabulary and summing the ranked probabilities is one way to implement nucleus filtering. Our cost comparison extrapolates from measured layers of a bitonic sorting network; it is not a measurement of the sorting method of Mazzone et al.

\section{Discussion and Limitations}
\label{sec:discussion}

\paragraph{What we evaluated.}
We analyzed the algorithm as printed by Avitan et al.~\cite{avitan2025}. The authors' HELayers implementation is not public, and we cannot tell whether it differs from the paper. We use exact argmax in the distribution study. In our CutMax checks the polynomial did not change the winning token, but those checks do not cover other implementations or inputs. Our text measures are proxies; we did not run a human study. The generation results for \textsc{ThreshTop} come from plaintext simulation, not encrypted generation. The CKKS results cover positions from two model vocabularies on CPU servers. The original sparse-secret run failed on one of \cv{ck.n.pos} positions, and the uniform-secret run produced two corrupted samples out of \cv{ut.draws}.

\paragraph{Choosing a sampler.}
For tasks that benefit from several different draws, the printed sampler often gives up the advantage of top-p over greedy decoding. Tuned softmax is a cheaper option if draws in the tail are acceptable. If a service needs the nucleus itself, our threshold search approximates it subject to Proposition~\ref{thm:contract}; our measured first-sample cost was about \cv{so.ratio.first} times that of the softmax-only comparator, with one failed position in \cv{ck.n.pos} in the original run. The logit range also needs to be set for the model. One model exceeded our default range on \cv{a1ck.phi.viol} of the vectors we checked.

\paragraph{What the client learns.}
The intended interface gives the client one sampled token per position, with fresh server-chosen randomness. Client control of the uniform $v$ or repeated access to the same mask would change what the interface reveals. Reusing a mask for multiple draws in our cost measurements is not a client-facing feature.
The client decrypts a vector, not just an index. Unselected slots are close to zero but can still be informative. With sparse secrets, the median largest residual per draw is \cv{lk.c1.maxr}. Ranking unselected slots by residual magnitude distinguishes in-nucleus tokens from the rest with median AUC \cv{lk.c1.auc} and precision \cv{lk.c1.prec} at the nucleus size (\cv{lk.ut.auc} and \cv{lk.ut.prec} under uniform secrets). The association with token probabilities is much weaker (median Spearman correlation \cv{lk.c1.rho}). The decrypted output therefore reveals some information about nucleus membership beyond the selected token.

We tested a sanitizing step for the decrypted vector. The server applies a cleaning polynomial, bringing slots within $10^{-7}$ of $0$ or $1$, then adds independent Gaussian noise of standard deviation $2^{-4}$. The client obtains the token by argmax. On \cv{e9.rows} pre-registered scored positions it matched exact top-p in \cv{e9.eqexact} draws (largest noise \cv{e9.noise}). Residual rankings had median AUC \cv{e9.auc.lo} to \cv{e9.auc.hi} and precision \cv{e9.prec}; the bound from the remaining offsets on TV from pure noise is \cv{e9.tv} (KL at most \cv{e9.kl}). The step cost one bootstrap and about \cv{e9.extra} seconds per sample. On the one uniform-secret position we ran, the output had enough levels, the step cost about \cv{e9.ut.extra} seconds per sample, and argmax still matched the exact draws (\cv{e9.ut.eq}). This analysis does not establish circuit privacy of the ciphertext, which we did not implement.

\paragraph{What the server learns.}
A failed decryption is visible to the client; a retry can reveal it to the server. We observed one failure in \cv{ck.n.pos} positions. Real-part projection removed it at that position (Section~\ref{sec:fix-ckks}). Fixed-cost retries and parameter choices that make failures rare are possible mitigations; we did not evaluate them as mitigations for this signal. The protocol gives the server a fresh encryption at the next step rather than a decrypted vector. We assume this interface; we do not resolve the broader security questions posed by approximate homomorphic encryption~\cite{limicciancio2021} or prove end-to-end privacy. The parameter table behind the sparse-secret runs' 128-bit label does not assume sparse secrets (Appendix~\ref{app:ckksparams}). The run with uniform ternary secrets met the acceptance criterion at \cv{ut.ratio.pos} times the cost, but two samples were corrupted.

\paragraph{Latency and testing.}
At a measured first-sample cost of about \cv{ck.first.min} minutes per token on one CPU, the decoding step alone would take days for 500 tokens. Threshold search adds vocabulary-wide comparisons before the prefix sum and the draw. We did not measure a GPU implementation. The result establishes feasibility at individual decoding positions, not interactive serving.

An out-of-nucleus count misses lost mass, and a histogram alone does not specify how close the sampler is to its intended law. A conformance test needs a target distribution. One can use an exact law, as in~\eqref{eq:exact}, or compare to a reference sampler statistically. This distinction also matters when approximating a plaintext decoding rule.

\section{Conclusion}
\label{sec:conclusion}
The printed encrypted sampler uses a one-logit window, not the cumulative-mass cutoff of top-p. Changing the noise distribution cannot fix that mismatch as long as the noise is independent of the logits and selection uses argmax in the regime of Theorem~\ref{thm:impossible}. At the tested setting, the printed sampler was close to greedy on real logits and reduced the benefits of repeated draws. Computing the cutoff under CKKS gave hard masks close to the nucleus on completed positions, at substantially higher cost. A private service that promises the same decoder as its plaintext counterpart should specify and test the distribution it returns.

\appendix
\section*{Ethics}
We study the correctness and cost of decoding algorithms on public models and datasets used under their licenses. The generated text comes from those models on public prompts. The study uses no user data, human subjects or deployed service, so we did not seek ethics board review.
We analyze a published algorithm from its printed description. We did not test a production system, present an attack or contact its authors during the study.

\section*{Data and Code Availability}
The study archive retains the implementation and analysis materials. No code, generated text, or other study artifact is released with this preprint.
Model weights and datasets are public; we record their exact revisions and file hashes.

\section*{Use of AI}
AI-based tools were used extensively in this work.
Language-model agents assisted with the literature search and with reading papers and code, wrote and ran experiment code under human-specified, pre-registered protocols, drafted and revised the text, and served as pre-submission reviewers.
Every measured number in the paper is generated by a script from recorded outputs, and every reference was retrieved from its bibliographic record.
The human authors chose the research question and its scope, set the standards that the protocols, analyses and paper had to meet, reviewed the results and decided what to report; they take full responsibility for the accuracy, originality and integrity of the work.

\bibliographystyle{ACM-Reference-Format}
\bibliography{refs}

\section{Proofs}
\label{app:proofs}

\paragraph{Theorem~\ref{thm:impossible} for general $V$.}
Let $V\geq3$ and $1/V<p<1$.
Write unnormalized softmax weights $(1,a,b_3,\dots,b_V)$ with $(1/p-1)/(V-1)<a<\min(1,1/p-1)$ and $0<b_j<a$.
When every $b_j$ is close to $0$, the first token has mass above $p$, since $a<1/p-1$; so the nucleus is $\{1\}$ and token $2$ is excluded.
When every $b_j$ is close to $a$, the first token has mass $1/(1+(V-1)a)<p$, and token $2$, being the second largest, is in the nucleus.
Raising the $b_j$ one at a time from the first configuration to the second, some single increase moves the first token's mass across $p$; at that step only a rival of token $2$ increased, while token $2$ moved from excluded to included and its top-p probability became positive.
The coupled noise-and-argmax choices cannot exhibit this change. The construction can avoid equality with $p$. It can also avoid noisy ties when the noise law has atoms: the atoms in each pairwise noise difference are at most countable.

\paragraph{Proposition~\ref{thm:contract}.}
$S(\theta)$ is non-increasing, and $S(\theta)\geq p$ if and only if $\theta\leq\theta^\ast$: for $\theta\leq\theta^\ast$ the sum contains the whole nucleus prefix, and for $\theta>\theta^\ast$ it contains only tokens strictly above the boundary group, whose mass is below $p$ by the minimality of the nucleus.
With exact comparisons, binary search keeps the invariant $S(\mathrm{lo})\geq p$ and returns $\hat\theta$ in the grid cell of width $\Delta$ that contains $\theta^\ast$.
Consider one tested threshold $\theta_j$ and the computed statistic $D_j=\sum_i\hat q_i(\mu_i-p)$ with $\mu_i=h(u_i-\theta_j)$.
The decision input is $D_j=\kappa(\hat S(\theta_j)-p)$ with $\kappa=\sum_i\hat q_i$; dividing by $\kappa>0$ does not change its sign, and by (ii) each normalized weight $w_i=\hat q_i/\sum_j\hat q_j$ satisfies $|w_i-q_i|\leq q_i\,2\rho/(1-\rho)$, so the normalized weights differ from $q$ by at most $2\rho/(1-\rho)$ in total.
Tokens farther than $\beta$ from $\theta_j$ contribute $\mu_i$ within $\eta+\xi$ of their indicator by (i) and (iii); the remaining tokens have true mass at most $m_j$, the first term of $\gamma_j$, and contribute a value in $[0,1]$ each because $h$ maps into $[0,1]$.
Hence the normalized statistic is within $\gamma_j$ of $S(\theta_j)-p$, and if $|S(\theta_j)-p|>\gamma_j$ its sign is the exact one.
If $\kappa(|S(\theta_j)-p|-\gamma_j)>\epsilon_D$, then $|D_j|>\epsilon_D$ and $D_j$ has the sign of $S(\theta_j)-p$. By (iv) the decision is outside the band on the correct side and differs from the corresponding Boolean value by at most $\eta$ plus $\xi$ from (iii).
The next state adds the decided value times the public half-width $w_r$. Its accumulated error is at most $(\eta+\xi)\sum_r w_r\leq(\eta+\xi)W_0$. This drift motivates counting the tokens within $\beta=\epsilon_t+\xi+(\eta+\xi)W_0$ of the tested threshold in $\gamma_j$. Induction gives the exact decision at each round and the same bound $(\eta+\xi)W_0$ on the deviation of the final threshold.
The final mask is $h(u_i-\hat\theta)$; by sign preservation, its exact-arithmetic value is at least $1/2$ exactly when $u_i\geq\hat\theta$, and by (iii) the computed value can cross $1/2$ only for tokens within $\beta$ of $\hat\theta$.
Since $\hat\theta$ lies at most $\Delta$ below $\theta^\ast$, the hard mask differs from the threshold nucleus only on tokens within $\Delta+\beta$ of $\theta^\ast$.
For the sampler, the exact-indicator output is the one-hot vector of the index $i$ with $C_{i-1}<vM\leq C_i$; if every $|C_j-vM|$ exceeds $\epsilon_s+\xi$, each $h(C_j-vM)$ is within $\eta+\xi$ of its indicator, so each output slot $h(C_i-vM)-h(C_{i-1}-vM)$ is within $2\eta+2\xi$ of that one-hot vector.
If every masked-out token adds at most $\zeta$ to the prefix sums, the prefix sums lie within $V\zeta$ of the $|\mathrm{mask}|+1$ values they take at kept tokens, so for a uniform $v$, $vM$ falls within $\epsilon_s+\xi$ of some prefix sum with probability at most $2(|\mathrm{mask}|+1)(\epsilon_s+\xi+V\zeta)/M$.

\section{CKKS parameters}
\label{app:ckksparams}
The sign polynomials are those of Cheon et al.~\cite{cheon2020comp}: $f(x)=(35x-35x^3+21x^5-5x^7)/16$ and $g(x)=(4589x-16577x^3+25614x^5-12860x^7)/1024$.
We use OpenFHE v1.6.1 with CKKS RNS and ring dimension $N=2^{17}$.
The \texttt{HEStd\_128\_classic} setting checks the parameters against the HomomorphicEncryption.org table when generating the context.
Messages use sparse packing with 32{,}768 slots, and replicated scalars are bootstrapped with an 8-slot precomputation.
The modulus chain has a 60-bit first modulus and 59-bit scaling moduli with multiplicative depth 42; bootstrapping (FLEXIBLEAUTOEXT rescaling, level budget $[3,3]$) consumes 16 levels and leaves 26.
We use hybrid key switching, error standard deviation $3.19$, and OpenFHE's \texttt{SPARSE\_ENCAPSULATED} secrets: a sparse ternary secret of Hamming weight 192, with a weight-32 secret inside bootstrapping.
OpenFHE recommends this distribution for CKKS bootstrapping and offers uniform ternary secrets for applications that must follow the security guidelines; its security check uses the ternary table regardless of the Hamming weight.
Thus our main runs do not follow the guidelines' uniform-secret assumption, and the 128-bit label should be read with this caveat; Section~\ref{sec:fix-ckks} repeats the scored run with uniform ternary secrets, at 22 levels after bootstrapping.
With uniform ternary secrets, the single-iteration bootstrapping error we measured was $\cv{ck.bench.B1.err1}$ instead of $\cv{ck.bench.B3.err1}$.

\section{Additional CKKS runs}
\label{app:ckksmore}
\paragraph{A larger vocabulary.}
We pack the 151{,}936 tokens of Qwen2.5-0.5B into five ciphertexts. With the original circuit, \cv{k152.c1.done} positions completed and one decryption was rejected. With the real-part projection, \cv{k152.c2.done} completed. The resulting hard masks were within TV $0.01$ of top-p (maximum \cv{k152.tvmax}) and exact on \cv{k152.c2.exact} positions. The \cv{k152.c2.inH} draws fell inside the nucleus and matched exact top-p with the same uniform. The cost was \cv{k152.wall.h} hours per position and \cv{k152.draw.s} seconds per extra draw.

\paragraph{Stress inputs.}
We also ran pre-registered hard inputs with sparse secrets.
Temperatures $0.7$ and $1.3$ and nucleus masses $0.5$ and $0.95$ on real logits completed on \cv{st.s12.done} positions with all \cv{st.s12.inH} samples inside the nucleus.
A synthetic input whose boundary mass lies within $10^{-4}$ of $p$, and one whose logits touch the edges of the public range, both gave the exact nucleus.
A group of tied logits that straddles the boundary gave the threshold nucleus (\cv{st.tie.TN} tokens) rather than the index-ordered nucleus (\cv{st.tie.H}), as designed; the two differ by TV \cv{st.tie.tvH}.
With \cv{st.s3d.nb} of the 32 uniforms placed just below prefix boundaries (relative distance $5\times10^{-5}$), all samples equaled exact top-p sampling (\cv{st.s3d.agree}); one, whose $vM$ fell inside the sampler band, was not a clean one-hot vector but still peaked at the correct token (\cv{st.s3d.noh} clean).
All \cv{st.alldone} stress positions completed, and none of their search decisions differed from exact arithmetic.

\section{Private samplers we audited}
\label{app:audit}
Table~\ref{tab:audit} distinguishes the stated sampling law from the rule we inspected. Tyche's variant is described in the authors' version. The CipherGPT result is from the public code snapshot and its test normalization (Section~\ref{sec:contract-others}), not from the journal text. For the softmax samplers, ``consistent'' refers to the stated design target, not an independent distributional measurement.

\begin{table}[!htb]
\caption{Private samplers and their contracts. ``Claim'' is the distribution the work states; ``Check'' is what its printed algorithm or released code computes.}
\label{tab:audit}
\small
\begin{tabular}{@{}p{1.6cm}p{1.0cm}p{1.9cm}p{2.9cm}@{}}
\toprule
System & Setting & Claim & Check \\
\midrule
Avitan et al.~\cite{avitan2025} & CKKS & top-p, exact & support is the one-logit window for every $p$ (Sec.~\ref{sec:contract}) \\
Tyche~\cite{tyche2026} & TFHE & selection, stated to sharpen the law & random-multiplication argmax sharpens the law (TV \cv{tyche.tv.lo}--\cv{tyche.tv.hi} on three small vectors) \\
CipherGPT~\cite{ciphergpt2026} & 2PC & top-k, then categorical & off-by-one in released sampler, at most $N/4096$ per draw; end-to-end code does not call it \\
Hyperion~\cite{hyperion2026} & CKKS & softmax sampling, approximate & consistent; no top-p or top-k by design \\
Rho et al.~\cite{rho2025tsp} & CKKS & softmax sampling, approximate & consistent; evaluated in plaintext \\
POST~\cite{post2025} & 2PC & speculative sampling, exact & consistent with the acceptance rule \\
\bottomrule
\end{tabular}
\end{table}

\section{Qualification checks}
\label{app:qual}
We used the checks in Table~\ref{tab:qual} to qualify the implementations before scoring.

\begin{table}[!htb]
\caption{Qualification checks (all passed before scoring).}
\label{tab:qual}
\small
\begin{tabular}{@{}p{4.3cm}p{3.2cm}@{}}
\toprule
Check & Result \\
\midrule
$1/8$ closed form, \eqref{eq:exact} & error \cv{g0.closed.err} \\
Exact ties & error \cv{g0.ties.err} \\
Monte Carlo, $10^6$ draws per position & \cv{g0.mc.pass} of \cv{g0.mc.n} positions within 5 SE \\
Quadrature order doubled & max change \cv{g0.qorder} \\
Full-vocabulary vs.\ truncated code & max $|\Delta\mathrm{TV}|$ \cv{g0.parent.dtv} \\
Top-p reference vs.\ Transformers & \cv{g0.hf.eq} kept sets equal \\
Samplers in Transformers (cross-check only), chi-square & minimum $p$-value \cv{g0.proc.minp} \\
\textsc{ThreshTop} simulation: agreement of the GPU port with the CKKS-schedule reference (not distance to top-p; masks on 32K-token vectors, samples from 84 runs with 8 uniforms each on 32K to 152K tokens) & masks \cv{g0.a1ck.mask}; samples \cv{g0.a1ck.idx} \\
Samplers used for scoring (vLLM), \cv{g0.procv.n} chi-square tests & minimum $p$-value \cv{g0.procv.minp} \\
HumanEval sandbox, canonical solutions & \cv{g0.he.canon} pass \\
\bottomrule
\end{tabular}
\end{table}

\section{Generation engine cross-check}
\label{app:engine}
We began with the Transformers \texttt{generate} loop. It was too slow for the full study, so we switched to vLLM before computing the downstream metrics and kept the earlier runs as a cross-check. The same sampling code chooses the token from logits in both engines.
On the \cv{eng.oe.n} samplers that both engines ran for Qwen2.5-0.5B on WritingPrompts, distinct-4 differs by at most \cv{eng.oe.maxd4}; \textsc{BetaCut} at $p=0.9$ gives \cv{eng.oe.ALG.m2} (Transformers) and \cv{eng.oe.ALG.m2v} (vLLM), against \cv{eng.oe.TOPP.m2} and \cv{eng.oe.TOPP.m2v} for top-p.
On GSM8K with Qwen2.5-7B-Instruct, pass@8 differs by at most \cv{eng.gsm.maxpk} points over \cv{eng.gsm.n} samplers and mean accuracy by at most \cv{eng.gsm.maxacc} points; the gap between \textsc{BetaCut} and top-p is \cv{eng.gsm.ALG.m2} against \cv{eng.gsm.TOPP.m2} in Transformers and \cv{eng.gsm.ALG.m2v} against \cv{eng.gsm.TOPP.m2v} in vLLM.
The largest differences occur for greedy-like samplers on open-ended text, whose loops are sensitive to small numerical differences in the logits.

\section{Downstream results per model}
\label{app:down}
Table~\ref{tab:down} breaks down the reasoning and code comparisons from Figure~\ref{fig:down} by model.

\begin{table*}[t]
\caption{Mean accuracy of one sample / pass@$k$ (percent) at $p=0.9$, $T=1$. GSM8K: 500 problems, $k=8$; MATH-500: 200 problems, $k=4$; HumanEval: 164 problems, $k=8$. Greedy decoding has one sample per problem.}
\label{tab:down}
\small
\begin{tabular}{@{}llcccc@{}}
\toprule
Task & Model & Greedy & \textsc{BetaCut} & Top-p & \textsc{ThreshTop} (sim.) \\
\midrule
GSM8K & Qwen2.5-7B-I & \cv{m2.GSM.qwen7i.GREEDY.acc} & \cv{m2.GSM.qwen7i.ALG0.9.acc} / \cv{m2.GSM.qwen7i.ALG0.9.pk} & \cv{m2.GSM.qwen7i.TOPP0.9.acc} / \cv{m2.GSM.qwen7i.TOPP0.9.pk} & \cv{m2.GSM.qwen7i.A1CK0.9.acc} / \cv{m2.GSM.qwen7i.A1CK0.9.pk} \\
 & OLMo-2-7B-I & \cv{m2.GSM.olmo7i.GREEDY.acc} & \cv{m2.GSM.olmo7i.ALG0.9.acc} / \cv{m2.GSM.olmo7i.ALG0.9.pk} & \cv{m2.GSM.olmo7i.TOPP0.9.acc} / \cv{m2.GSM.olmo7i.TOPP0.9.pk} & \cv{m2.GSM.olmo7i.A1CK0.9.acc} / \cv{m2.GSM.olmo7i.A1CK0.9.pk} \\
 & Phi-3.5-mini-I & \cv{m2.GSM.phi35.GREEDY.acc} & \cv{m2.GSM.phi35.ALG0.9.acc} / \cv{m2.GSM.phi35.ALG0.9.pk} & \cv{m2.GSM.phi35.TOPP0.9.acc} / \cv{m2.GSM.phi35.TOPP0.9.pk} & \cv{m2.GSM.phi35.A1CK0.9.acc} / \cv{m2.GSM.phi35.A1CK0.9.pk} \\
 & Granite-3.3-8B-I & \cv{m2.GSM.granite.GREEDY.acc} & \cv{m2.GSM.granite.ALG0.9.acc} / \cv{m2.GSM.granite.ALG0.9.pk} & \cv{m2.GSM.granite.TOPP0.9.acc} / \cv{m2.GSM.granite.TOPP0.9.pk} & \cv{m2.GSM.granite.A1CK0.9.acc} / \cv{m2.GSM.granite.A1CK0.9.pk} \\
 & Mistral-7B-I & \cv{m2.GSM.mistral7i.GREEDY.acc} & \cv{m2.GSM.mistral7i.ALG0.9.acc} / \cv{m2.GSM.mistral7i.ALG0.9.pk} & \cv{m2.GSM.mistral7i.TOPP0.9.acc} / \cv{m2.GSM.mistral7i.TOPP0.9.pk} & \cv{m2.GSM.mistral7i.A1CK0.9.acc} / \cv{m2.GSM.mistral7i.A1CK0.9.pk} \\
\midrule
MATH-500 & Qwen2.5-7B-I & \cv{m2.MATH.qwen7i.GREEDY.acc} & \cv{m2.MATH.qwen7i.ALG0.9.acc} / \cv{m2.MATH.qwen7i.ALG0.9.pk} & \cv{m2.MATH.qwen7i.TOPP0.9.acc} / \cv{m2.MATH.qwen7i.TOPP0.9.pk} & \cv{m2.MATH.qwen7i.A1CK0.9.acc} / \cv{m2.MATH.qwen7i.A1CK0.9.pk} \\
 & OLMo-2-7B-I & \cv{m2.MATH.olmo7i.GREEDY.acc} & \cv{m2.MATH.olmo7i.ALG0.9.acc} / \cv{m2.MATH.olmo7i.ALG0.9.pk} & \cv{m2.MATH.olmo7i.TOPP0.9.acc} / \cv{m2.MATH.olmo7i.TOPP0.9.pk} & \cv{m2.MATH.olmo7i.A1CK0.9.acc} / \cv{m2.MATH.olmo7i.A1CK0.9.pk} \\
 & Phi-3.5-mini-I & \cv{m2.MATH.phi35.GREEDY.acc} & \cv{m2.MATH.phi35.ALG0.9.acc} / \cv{m2.MATH.phi35.ALG0.9.pk} & \cv{m2.MATH.phi35.TOPP0.9.acc} / \cv{m2.MATH.phi35.TOPP0.9.pk} & \cv{m2.MATH.phi35.A1CK0.9.acc} / \cv{m2.MATH.phi35.A1CK0.9.pk} \\
 & Granite-3.3-8B-I & \cv{m2.MATH.granite.GREEDY.acc} & \cv{m2.MATH.granite.ALG0.9.acc} / \cv{m2.MATH.granite.ALG0.9.pk} & \cv{m2.MATH.granite.TOPP0.9.acc} / \cv{m2.MATH.granite.TOPP0.9.pk} & \cv{m2.MATH.granite.A1CK0.9.acc} / \cv{m2.MATH.granite.A1CK0.9.pk} \\
 & Mistral-7B-I & \cv{m2.MATH.mistral7i.GREEDY.acc} & \cv{m2.MATH.mistral7i.ALG0.9.acc} / \cv{m2.MATH.mistral7i.ALG0.9.pk} & \cv{m2.MATH.mistral7i.TOPP0.9.acc} / \cv{m2.MATH.mistral7i.TOPP0.9.pk} & \cv{m2.MATH.mistral7i.A1CK0.9.acc} / \cv{m2.MATH.mistral7i.A1CK0.9.pk} \\
\midrule
HumanEval & Qwen2.5-Coder-7B-I & \cv{m2.CODE.qcoder.GREEDY.acc} & \cv{m2.CODE.qcoder.ALG0.9.acc} / \cv{m2.CODE.qcoder.ALG0.9.pk} & \cv{m2.CODE.qcoder.TOPP0.9.acc} / \cv{m2.CODE.qcoder.TOPP0.9.pk} & \cv{m2.CODE.qcoder.A1CK0.9.acc} / \cv{m2.CODE.qcoder.A1CK0.9.pk} \\
 & Qwen2.5-7B-I & \cv{m2.CODE.qwen7i.GREEDY.acc} & \cv{m2.CODE.qwen7i.ALG0.9.acc} / \cv{m2.CODE.qwen7i.ALG0.9.pk} & \cv{m2.CODE.qwen7i.TOPP0.9.acc} / \cv{m2.CODE.qwen7i.TOPP0.9.pk} & \cv{m2.CODE.qwen7i.A1CK0.9.acc} / \cv{m2.CODE.qwen7i.A1CK0.9.pk} \\
 & Granite-3.3-8B-I & \cv{m2.CODE.granite.GREEDY.acc} & \cv{m2.CODE.granite.ALG0.9.acc} / \cv{m2.CODE.granite.ALG0.9.pk} & \cv{m2.CODE.granite.TOPP0.9.acc} / \cv{m2.CODE.granite.TOPP0.9.pk} & \cv{m2.CODE.granite.A1CK0.9.acc} / \cv{m2.CODE.granite.A1CK0.9.pk} \\
\bottomrule
\end{tabular}
\end{table*}

\section{All generation arms}
\label{app:allarms}
Table~\ref{tab:allarms} lists every generation arm on every task, and Table~\ref{tab:ci} gives paired bootstrap confidence intervals for the differences from top-p at $p=0.9$.
BC is \textsc{BetaCut} (cap: $\alpha=0.486$); TT is the \textsc{ThreshTop} circuit we run under CKKS and TT$'$ an earlier parameterization, both simulated in plaintext; Soft$_{.95}$ is softmax sampling at the held-out temperature $0.95$; Min-p $e^{-1}$ keeps \\textsc{BetaCut}'s support with softmax weights. A generation counts as looping if its last 64 tokens repeat with a period of at most 32 tokens. Table~\ref{tab:fmt} gives the writing results with an instruction-style template.

\begin{table*}[!htb]
\caption{All generation arms at $T=1$ (softmax at $T=0.95$ for Soft$_{.95}$). Greedy decoding has one sample per prompt.}
\label{tab:allarms}
\scriptsize
\setlength{\tabcolsep}{3pt}
\begin{tabular}{@{}lrrrrrrrrrrrr@{}}
\toprule
Model & Gr. & Soft & Soft$_{.95}$ & Top-p .9 & Top-p .95 & BC .9 & BC .95 & BC cap & Min-p .1 & Min-p $e^{-1}$ & TT$'$ & TT \\
\midrule
\multicolumn{13}{@{}l}{\emph{GSM8K pass@8 (\%)}} \\
Qwen2.5-7B-I & \cv{arm.GSM.pass_k.qwen7i.GREEDY} & \cv{arm.GSM.pass_k.qwen7i.SOFT} & \cv{arm.GSM.pass_k.qwen7i.SOFTT} & \cv{arm.GSM.pass_k.qwen7i.TOPP0.9} & \cv{arm.GSM.pass_k.qwen7i.TOPP0.95} & \cv{arm.GSM.pass_k.qwen7i.ALG0.9} & \cv{arm.GSM.pass_k.qwen7i.ALG0.95} & \cv{arm.GSM.pass_k.qwen7i.ALGcap} & \cv{arm.GSM.pass_k.qwen7i.MINP0.1} & \cv{arm.GSM.pass_k.qwen7i.MINPe} & \cv{arm.GSM.pass_k.qwen7i.A1M0.9} & \cv{arm.GSM.pass_k.qwen7i.A1CK0.9} \\
OLMo-2-7B-I & \cv{arm.GSM.pass_k.olmo7i.GREEDY} & \cv{arm.GSM.pass_k.olmo7i.SOFT} & \cv{arm.GSM.pass_k.olmo7i.SOFTT} & \cv{arm.GSM.pass_k.olmo7i.TOPP0.9} & \cv{arm.GSM.pass_k.olmo7i.TOPP0.95} & \cv{arm.GSM.pass_k.olmo7i.ALG0.9} & \cv{arm.GSM.pass_k.olmo7i.ALG0.95} & \cv{arm.GSM.pass_k.olmo7i.ALGcap} & \cv{arm.GSM.pass_k.olmo7i.MINP0.1} & \cv{arm.GSM.pass_k.olmo7i.MINPe} & \cv{arm.GSM.pass_k.olmo7i.A1M0.9} & \cv{arm.GSM.pass_k.olmo7i.A1CK0.9} \\
Phi-3.5-mini-I & \cv{arm.GSM.pass_k.phi35.GREEDY} & \cv{arm.GSM.pass_k.phi35.SOFT} & \cv{arm.GSM.pass_k.phi35.SOFTT} & \cv{arm.GSM.pass_k.phi35.TOPP0.9} & \cv{arm.GSM.pass_k.phi35.TOPP0.95} & \cv{arm.GSM.pass_k.phi35.ALG0.9} & \cv{arm.GSM.pass_k.phi35.ALG0.95} & \cv{arm.GSM.pass_k.phi35.ALGcap} & \cv{arm.GSM.pass_k.phi35.MINP0.1} & \cv{arm.GSM.pass_k.phi35.MINPe} & \cv{arm.GSM.pass_k.phi35.A1M0.9} & \cv{arm.GSM.pass_k.phi35.A1CK0.9} \\
Granite-3.3-8B-I & \cv{arm.GSM.pass_k.granite.GREEDY} & \cv{arm.GSM.pass_k.granite.SOFT} & \cv{arm.GSM.pass_k.granite.SOFTT} & \cv{arm.GSM.pass_k.granite.TOPP0.9} & \cv{arm.GSM.pass_k.granite.TOPP0.95} & \cv{arm.GSM.pass_k.granite.ALG0.9} & \cv{arm.GSM.pass_k.granite.ALG0.95} & \cv{arm.GSM.pass_k.granite.ALGcap} & \cv{arm.GSM.pass_k.granite.MINP0.1} & \cv{arm.GSM.pass_k.granite.MINPe} & \cv{arm.GSM.pass_k.granite.A1M0.9} & \cv{arm.GSM.pass_k.granite.A1CK0.9} \\
Mistral-7B-I & \cv{arm.GSM.pass_k.mistral7i.GREEDY} & \cv{arm.GSM.pass_k.mistral7i.SOFT} & \cv{arm.GSM.pass_k.mistral7i.SOFTT} & \cv{arm.GSM.pass_k.mistral7i.TOPP0.9} & \cv{arm.GSM.pass_k.mistral7i.TOPP0.95} & \cv{arm.GSM.pass_k.mistral7i.ALG0.9} & \cv{arm.GSM.pass_k.mistral7i.ALG0.95} & \cv{arm.GSM.pass_k.mistral7i.ALGcap} & \cv{arm.GSM.pass_k.mistral7i.MINP0.1} & \cv{arm.GSM.pass_k.mistral7i.MINPe} & \cv{arm.GSM.pass_k.mistral7i.A1M0.9} & \cv{arm.GSM.pass_k.mistral7i.A1CK0.9} \\
\multicolumn{13}{@{}l}{\emph{MATH-500 pass@4 (\%)}} \\
Qwen2.5-7B-I & \cv{arm.MATH.pass_k.qwen7i.GREEDY} & \cv{arm.MATH.pass_k.qwen7i.SOFT} & \cv{arm.MATH.pass_k.qwen7i.SOFTT} & \cv{arm.MATH.pass_k.qwen7i.TOPP0.9} & \cv{arm.MATH.pass_k.qwen7i.TOPP0.95} & \cv{arm.MATH.pass_k.qwen7i.ALG0.9} & \cv{arm.MATH.pass_k.qwen7i.ALG0.95} & \cv{arm.MATH.pass_k.qwen7i.ALGcap} & \cv{arm.MATH.pass_k.qwen7i.MINP0.1} & \cv{arm.MATH.pass_k.qwen7i.MINPe} & \cv{arm.MATH.pass_k.qwen7i.A1M0.9} & \cv{arm.MATH.pass_k.qwen7i.A1CK0.9} \\
OLMo-2-7B-I & \cv{arm.MATH.pass_k.olmo7i.GREEDY} & \cv{arm.MATH.pass_k.olmo7i.SOFT} & \cv{arm.MATH.pass_k.olmo7i.SOFTT} & \cv{arm.MATH.pass_k.olmo7i.TOPP0.9} & \cv{arm.MATH.pass_k.olmo7i.TOPP0.95} & \cv{arm.MATH.pass_k.olmo7i.ALG0.9} & \cv{arm.MATH.pass_k.olmo7i.ALG0.95} & \cv{arm.MATH.pass_k.olmo7i.ALGcap} & \cv{arm.MATH.pass_k.olmo7i.MINP0.1} & \cv{arm.MATH.pass_k.olmo7i.MINPe} & \cv{arm.MATH.pass_k.olmo7i.A1M0.9} & \cv{arm.MATH.pass_k.olmo7i.A1CK0.9} \\
Phi-3.5-mini-I & \cv{arm.MATH.pass_k.phi35.GREEDY} & \cv{arm.MATH.pass_k.phi35.SOFT} & \cv{arm.MATH.pass_k.phi35.SOFTT} & \cv{arm.MATH.pass_k.phi35.TOPP0.9} & \cv{arm.MATH.pass_k.phi35.TOPP0.95} & \cv{arm.MATH.pass_k.phi35.ALG0.9} & \cv{arm.MATH.pass_k.phi35.ALG0.95} & \cv{arm.MATH.pass_k.phi35.ALGcap} & \cv{arm.MATH.pass_k.phi35.MINP0.1} & \cv{arm.MATH.pass_k.phi35.MINPe} & \cv{arm.MATH.pass_k.phi35.A1M0.9} & \cv{arm.MATH.pass_k.phi35.A1CK0.9} \\
Granite-3.3-8B-I & \cv{arm.MATH.pass_k.granite.GREEDY} & \cv{arm.MATH.pass_k.granite.SOFT} & \cv{arm.MATH.pass_k.granite.SOFTT} & \cv{arm.MATH.pass_k.granite.TOPP0.9} & \cv{arm.MATH.pass_k.granite.TOPP0.95} & \cv{arm.MATH.pass_k.granite.ALG0.9} & \cv{arm.MATH.pass_k.granite.ALG0.95} & \cv{arm.MATH.pass_k.granite.ALGcap} & \cv{arm.MATH.pass_k.granite.MINP0.1} & \cv{arm.MATH.pass_k.granite.MINPe} & \cv{arm.MATH.pass_k.granite.A1M0.9} & \cv{arm.MATH.pass_k.granite.A1CK0.9} \\
Mistral-7B-I & \cv{arm.MATH.pass_k.mistral7i.GREEDY} & \cv{arm.MATH.pass_k.mistral7i.SOFT} & \cv{arm.MATH.pass_k.mistral7i.SOFTT} & \cv{arm.MATH.pass_k.mistral7i.TOPP0.9} & \cv{arm.MATH.pass_k.mistral7i.TOPP0.95} & \cv{arm.MATH.pass_k.mistral7i.ALG0.9} & \cv{arm.MATH.pass_k.mistral7i.ALG0.95} & \cv{arm.MATH.pass_k.mistral7i.ALGcap} & \cv{arm.MATH.pass_k.mistral7i.MINP0.1} & \cv{arm.MATH.pass_k.mistral7i.MINPe} & \cv{arm.MATH.pass_k.mistral7i.A1M0.9} & \cv{arm.MATH.pass_k.mistral7i.A1CK0.9} \\
\multicolumn{13}{@{}l}{\emph{HumanEval pass@8 (\%)}} \\
Qwen2.5-Coder-7B-I & \cv{arm.CODE.pass_k.qcoder.GREEDY} & \cv{arm.CODE.pass_k.qcoder.SOFT} & \cv{arm.CODE.pass_k.qcoder.SOFTT} & \cv{arm.CODE.pass_k.qcoder.TOPP0.9} & \cv{arm.CODE.pass_k.qcoder.TOPP0.95} & \cv{arm.CODE.pass_k.qcoder.ALG0.9} & \cv{arm.CODE.pass_k.qcoder.ALG0.95} & \cv{arm.CODE.pass_k.qcoder.ALGcap} & \cv{arm.CODE.pass_k.qcoder.MINP0.1} & \cv{arm.CODE.pass_k.qcoder.MINPe} & \cv{arm.CODE.pass_k.qcoder.A1M0.9} & \cv{arm.CODE.pass_k.qcoder.A1CK0.9} \\
Qwen2.5-7B-I & \cv{arm.CODE.pass_k.qwen7i.GREEDY} & \cv{arm.CODE.pass_k.qwen7i.SOFT} & \cv{arm.CODE.pass_k.qwen7i.SOFTT} & \cv{arm.CODE.pass_k.qwen7i.TOPP0.9} & \cv{arm.CODE.pass_k.qwen7i.TOPP0.95} & \cv{arm.CODE.pass_k.qwen7i.ALG0.9} & \cv{arm.CODE.pass_k.qwen7i.ALG0.95} & \cv{arm.CODE.pass_k.qwen7i.ALGcap} & \cv{arm.CODE.pass_k.qwen7i.MINP0.1} & \cv{arm.CODE.pass_k.qwen7i.MINPe} & \cv{arm.CODE.pass_k.qwen7i.A1M0.9} & \cv{arm.CODE.pass_k.qwen7i.A1CK0.9} \\
Granite-3.3-8B-I & \cv{arm.CODE.pass_k.granite.GREEDY} & \cv{arm.CODE.pass_k.granite.SOFT} & \cv{arm.CODE.pass_k.granite.SOFTT} & \cv{arm.CODE.pass_k.granite.TOPP0.9} & \cv{arm.CODE.pass_k.granite.TOPP0.95} & \cv{arm.CODE.pass_k.granite.ALG0.9} & \cv{arm.CODE.pass_k.granite.ALG0.95} & \cv{arm.CODE.pass_k.granite.ALGcap} & \cv{arm.CODE.pass_k.granite.MINP0.1} & \cv{arm.CODE.pass_k.granite.MINPe} & \cv{arm.CODE.pass_k.granite.A1M0.9} & \cv{arm.CODE.pass_k.granite.A1CK0.9} \\
\multicolumn{13}{@{}l}{\emph{GSM8K one-sample accuracy (\%)}} \\
Qwen2.5-7B-I & \cv{arm.GSM.mean_acc.qwen7i.GREEDY} & \cv{arm.GSM.mean_acc.qwen7i.SOFT} & \cv{arm.GSM.mean_acc.qwen7i.SOFTT} & \cv{arm.GSM.mean_acc.qwen7i.TOPP0.9} & \cv{arm.GSM.mean_acc.qwen7i.TOPP0.95} & \cv{arm.GSM.mean_acc.qwen7i.ALG0.9} & \cv{arm.GSM.mean_acc.qwen7i.ALG0.95} & \cv{arm.GSM.mean_acc.qwen7i.ALGcap} & \cv{arm.GSM.mean_acc.qwen7i.MINP0.1} & \cv{arm.GSM.mean_acc.qwen7i.MINPe} & \cv{arm.GSM.mean_acc.qwen7i.A1M0.9} & \cv{arm.GSM.mean_acc.qwen7i.A1CK0.9} \\
OLMo-2-7B-I & \cv{arm.GSM.mean_acc.olmo7i.GREEDY} & \cv{arm.GSM.mean_acc.olmo7i.SOFT} & \cv{arm.GSM.mean_acc.olmo7i.SOFTT} & \cv{arm.GSM.mean_acc.olmo7i.TOPP0.9} & \cv{arm.GSM.mean_acc.olmo7i.TOPP0.95} & \cv{arm.GSM.mean_acc.olmo7i.ALG0.9} & \cv{arm.GSM.mean_acc.olmo7i.ALG0.95} & \cv{arm.GSM.mean_acc.olmo7i.ALGcap} & \cv{arm.GSM.mean_acc.olmo7i.MINP0.1} & \cv{arm.GSM.mean_acc.olmo7i.MINPe} & \cv{arm.GSM.mean_acc.olmo7i.A1M0.9} & \cv{arm.GSM.mean_acc.olmo7i.A1CK0.9} \\
Phi-3.5-mini-I & \cv{arm.GSM.mean_acc.phi35.GREEDY} & \cv{arm.GSM.mean_acc.phi35.SOFT} & \cv{arm.GSM.mean_acc.phi35.SOFTT} & \cv{arm.GSM.mean_acc.phi35.TOPP0.9} & \cv{arm.GSM.mean_acc.phi35.TOPP0.95} & \cv{arm.GSM.mean_acc.phi35.ALG0.9} & \cv{arm.GSM.mean_acc.phi35.ALG0.95} & \cv{arm.GSM.mean_acc.phi35.ALGcap} & \cv{arm.GSM.mean_acc.phi35.MINP0.1} & \cv{arm.GSM.mean_acc.phi35.MINPe} & \cv{arm.GSM.mean_acc.phi35.A1M0.9} & \cv{arm.GSM.mean_acc.phi35.A1CK0.9} \\
Granite-3.3-8B-I & \cv{arm.GSM.mean_acc.granite.GREEDY} & \cv{arm.GSM.mean_acc.granite.SOFT} & \cv{arm.GSM.mean_acc.granite.SOFTT} & \cv{arm.GSM.mean_acc.granite.TOPP0.9} & \cv{arm.GSM.mean_acc.granite.TOPP0.95} & \cv{arm.GSM.mean_acc.granite.ALG0.9} & \cv{arm.GSM.mean_acc.granite.ALG0.95} & \cv{arm.GSM.mean_acc.granite.ALGcap} & \cv{arm.GSM.mean_acc.granite.MINP0.1} & \cv{arm.GSM.mean_acc.granite.MINPe} & \cv{arm.GSM.mean_acc.granite.A1M0.9} & \cv{arm.GSM.mean_acc.granite.A1CK0.9} \\
Mistral-7B-I & \cv{arm.GSM.mean_acc.mistral7i.GREEDY} & \cv{arm.GSM.mean_acc.mistral7i.SOFT} & \cv{arm.GSM.mean_acc.mistral7i.SOFTT} & \cv{arm.GSM.mean_acc.mistral7i.TOPP0.9} & \cv{arm.GSM.mean_acc.mistral7i.TOPP0.95} & \cv{arm.GSM.mean_acc.mistral7i.ALG0.9} & \cv{arm.GSM.mean_acc.mistral7i.ALG0.95} & \cv{arm.GSM.mean_acc.mistral7i.ALGcap} & \cv{arm.GSM.mean_acc.mistral7i.MINP0.1} & \cv{arm.GSM.mean_acc.mistral7i.MINPe} & \cv{arm.GSM.mean_acc.mistral7i.A1M0.9} & \cv{arm.GSM.mean_acc.mistral7i.A1CK0.9} \\
\multicolumn{13}{@{}l}{\emph{WritingPrompts distinct-4}} \\
Qwen2.5-0.5B & \cv{arm.OE.distinct4.qwen05.GREEDY} & \cv{arm.OE.distinct4.qwen05.SOFT} & \cv{arm.OE.distinct4.qwen05.SOFTT} & \cv{arm.OE.distinct4.qwen05.TOPP0.9} & \cv{arm.OE.distinct4.qwen05.TOPP0.95} & \cv{arm.OE.distinct4.qwen05.ALG0.9} & \cv{arm.OE.distinct4.qwen05.ALG0.95} & \cv{arm.OE.distinct4.qwen05.ALGcap} & \cv{arm.OE.distinct4.qwen05.MINP0.1} & \cv{arm.OE.distinct4.qwen05.MINPe} & \cv{arm.OE.distinct4.qwen05.A1M0.9} & \cv{arm.OE.distinct4.qwen05.A1CK0.9} \\
Mistral-7B & \cv{arm.OE.distinct4.mistral7.GREEDY} & \cv{arm.OE.distinct4.mistral7.SOFT} & \cv{arm.OE.distinct4.mistral7.SOFTT} & \cv{arm.OE.distinct4.mistral7.TOPP0.9} & \cv{arm.OE.distinct4.mistral7.TOPP0.95} & \cv{arm.OE.distinct4.mistral7.ALG0.9} & \cv{arm.OE.distinct4.mistral7.ALG0.95} & \cv{arm.OE.distinct4.mistral7.ALGcap} & \cv{arm.OE.distinct4.mistral7.MINP0.1} & \cv{arm.OE.distinct4.mistral7.MINPe} & \cv{arm.OE.distinct4.mistral7.A1M0.9} & \cv{arm.OE.distinct4.mistral7.A1CK0.9} \\
OLMo-2-7B & \cv{arm.OE.distinct4.olmo7.GREEDY} & \cv{arm.OE.distinct4.olmo7.SOFT} & \cv{arm.OE.distinct4.olmo7.SOFTT} & \cv{arm.OE.distinct4.olmo7.TOPP0.9} & \cv{arm.OE.distinct4.olmo7.TOPP0.95} & \cv{arm.OE.distinct4.olmo7.ALG0.9} & \cv{arm.OE.distinct4.olmo7.ALG0.95} & \cv{arm.OE.distinct4.olmo7.ALGcap} & \cv{arm.OE.distinct4.olmo7.MINP0.1} & \cv{arm.OE.distinct4.olmo7.MINPe} & \cv{arm.OE.distinct4.olmo7.A1M0.9} & \cv{arm.OE.distinct4.olmo7.A1CK0.9} \\
\multicolumn{13}{@{}l}{\emph{WritingPrompts MAUVE}} \\
Qwen2.5-0.5B & \cv{arm.OE.mauve.qwen05.GREEDY} & \cv{arm.OE.mauve.qwen05.SOFT} & \cv{arm.OE.mauve.qwen05.SOFTT} & \cv{arm.OE.mauve.qwen05.TOPP0.9} & \cv{arm.OE.mauve.qwen05.TOPP0.95} & \cv{arm.OE.mauve.qwen05.ALG0.9} & \cv{arm.OE.mauve.qwen05.ALG0.95} & \cv{arm.OE.mauve.qwen05.ALGcap} & \cv{arm.OE.mauve.qwen05.MINP0.1} & \cv{arm.OE.mauve.qwen05.MINPe} & \cv{arm.OE.mauve.qwen05.A1M0.9} & \cv{arm.OE.mauve.qwen05.A1CK0.9} \\
Mistral-7B & \cv{arm.OE.mauve.mistral7.GREEDY} & \cv{arm.OE.mauve.mistral7.SOFT} & \cv{arm.OE.mauve.mistral7.SOFTT} & \cv{arm.OE.mauve.mistral7.TOPP0.9} & \cv{arm.OE.mauve.mistral7.TOPP0.95} & \cv{arm.OE.mauve.mistral7.ALG0.9} & \cv{arm.OE.mauve.mistral7.ALG0.95} & \cv{arm.OE.mauve.mistral7.ALGcap} & \cv{arm.OE.mauve.mistral7.MINP0.1} & \cv{arm.OE.mauve.mistral7.MINPe} & \cv{arm.OE.mauve.mistral7.A1M0.9} & \cv{arm.OE.mauve.mistral7.A1CK0.9} \\
OLMo-2-7B & \cv{arm.OE.mauve.olmo7.GREEDY} & \cv{arm.OE.mauve.olmo7.SOFT} & \cv{arm.OE.mauve.olmo7.SOFTT} & \cv{arm.OE.mauve.olmo7.TOPP0.9} & \cv{arm.OE.mauve.olmo7.TOPP0.95} & \cv{arm.OE.mauve.olmo7.ALG0.9} & \cv{arm.OE.mauve.olmo7.ALG0.95} & \cv{arm.OE.mauve.olmo7.ALGcap} & \cv{arm.OE.mauve.olmo7.MINP0.1} & \cv{arm.OE.mauve.olmo7.MINPe} & \cv{arm.OE.mauve.olmo7.A1M0.9} & \cv{arm.OE.mauve.olmo7.A1CK0.9} \\
\multicolumn{13}{@{}l}{\emph{CNN/DailyMail ROUGE-L}} \\
Qwen2.5-7B-I & \cv{arm.SUM.rougeL.qwen7i.GREEDY} & \cv{arm.SUM.rougeL.qwen7i.SOFT} & \cv{arm.SUM.rougeL.qwen7i.SOFTT} & \cv{arm.SUM.rougeL.qwen7i.TOPP0.9} & \cv{arm.SUM.rougeL.qwen7i.TOPP0.95} & \cv{arm.SUM.rougeL.qwen7i.ALG0.9} & \cv{arm.SUM.rougeL.qwen7i.ALG0.95} & \cv{arm.SUM.rougeL.qwen7i.ALGcap} & \cv{arm.SUM.rougeL.qwen7i.MINP0.1} & \cv{arm.SUM.rougeL.qwen7i.MINPe} & \cv{arm.SUM.rougeL.qwen7i.A1M0.9} & \cv{arm.SUM.rougeL.qwen7i.A1CK0.9} \\
OLMo-2-7B-I & \cv{arm.SUM.rougeL.olmo7i.GREEDY} & \cv{arm.SUM.rougeL.olmo7i.SOFT} & \cv{arm.SUM.rougeL.olmo7i.SOFTT} & \cv{arm.SUM.rougeL.olmo7i.TOPP0.9} & \cv{arm.SUM.rougeL.olmo7i.TOPP0.95} & \cv{arm.SUM.rougeL.olmo7i.ALG0.9} & \cv{arm.SUM.rougeL.olmo7i.ALG0.95} & \cv{arm.SUM.rougeL.olmo7i.ALGcap} & \cv{arm.SUM.rougeL.olmo7i.MINP0.1} & \cv{arm.SUM.rougeL.olmo7i.MINPe} & \cv{arm.SUM.rougeL.olmo7i.A1M0.9} & \cv{arm.SUM.rougeL.olmo7i.A1CK0.9} \\
Phi-3.5-mini-I & \cv{arm.SUM.rougeL.phi35.GREEDY} & \cv{arm.SUM.rougeL.phi35.SOFT} & \cv{arm.SUM.rougeL.phi35.SOFTT} & \cv{arm.SUM.rougeL.phi35.TOPP0.9} & \cv{arm.SUM.rougeL.phi35.TOPP0.95} & \cv{arm.SUM.rougeL.phi35.ALG0.9} & \cv{arm.SUM.rougeL.phi35.ALG0.95} & \cv{arm.SUM.rougeL.phi35.ALGcap} & \cv{arm.SUM.rougeL.phi35.MINP0.1} & \cv{arm.SUM.rougeL.phi35.MINPe} & \cv{arm.SUM.rougeL.phi35.A1M0.9} & \cv{arm.SUM.rougeL.phi35.A1CK0.9} \\
Granite-3.3-8B-I & \cv{arm.SUM.rougeL.granite.GREEDY} & \cv{arm.SUM.rougeL.granite.SOFT} & \cv{arm.SUM.rougeL.granite.SOFTT} & \cv{arm.SUM.rougeL.granite.TOPP0.9} & \cv{arm.SUM.rougeL.granite.TOPP0.95} & \cv{arm.SUM.rougeL.granite.ALG0.9} & \cv{arm.SUM.rougeL.granite.ALG0.95} & \cv{arm.SUM.rougeL.granite.ALGcap} & \cv{arm.SUM.rougeL.granite.MINP0.1} & \cv{arm.SUM.rougeL.granite.MINPe} & \cv{arm.SUM.rougeL.granite.A1M0.9} & \cv{arm.SUM.rougeL.granite.A1CK0.9} \\
Mistral-7B-I & \cv{arm.SUM.rougeL.mistral7i.GREEDY} & \cv{arm.SUM.rougeL.mistral7i.SOFT} & \cv{arm.SUM.rougeL.mistral7i.SOFTT} & \cv{arm.SUM.rougeL.mistral7i.TOPP0.9} & \cv{arm.SUM.rougeL.mistral7i.TOPP0.95} & \cv{arm.SUM.rougeL.mistral7i.ALG0.9} & \cv{arm.SUM.rougeL.mistral7i.ALG0.95} & \cv{arm.SUM.rougeL.mistral7i.ALGcap} & \cv{arm.SUM.rougeL.mistral7i.MINP0.1} & \cv{arm.SUM.rougeL.mistral7i.MINPe} & \cv{arm.SUM.rougeL.mistral7i.A1M0.9} & \cv{arm.SUM.rougeL.mistral7i.A1CK0.9} \\
\multicolumn{13}{@{}l}{\emph{GSM8K majority vote of 8 (\%)}} \\
Qwen2.5-7B-I & \cv{arm.GSM.maj_k.qwen7i.GREEDY} & \cv{arm.GSM.maj_k.qwen7i.SOFT} & \cv{arm.GSM.maj_k.qwen7i.SOFTT} & \cv{arm.GSM.maj_k.qwen7i.TOPP0.9} & \cv{arm.GSM.maj_k.qwen7i.TOPP0.95} & \cv{arm.GSM.maj_k.qwen7i.ALG0.9} & \cv{arm.GSM.maj_k.qwen7i.ALG0.95} & \cv{arm.GSM.maj_k.qwen7i.ALGcap} & \cv{arm.GSM.maj_k.qwen7i.MINP0.1} & \cv{arm.GSM.maj_k.qwen7i.MINPe} & \cv{arm.GSM.maj_k.qwen7i.A1M0.9} & \cv{arm.GSM.maj_k.qwen7i.A1CK0.9} \\
OLMo-2-7B-I & \cv{arm.GSM.maj_k.olmo7i.GREEDY} & \cv{arm.GSM.maj_k.olmo7i.SOFT} & \cv{arm.GSM.maj_k.olmo7i.SOFTT} & \cv{arm.GSM.maj_k.olmo7i.TOPP0.9} & \cv{arm.GSM.maj_k.olmo7i.TOPP0.95} & \cv{arm.GSM.maj_k.olmo7i.ALG0.9} & \cv{arm.GSM.maj_k.olmo7i.ALG0.95} & \cv{arm.GSM.maj_k.olmo7i.ALGcap} & \cv{arm.GSM.maj_k.olmo7i.MINP0.1} & \cv{arm.GSM.maj_k.olmo7i.MINPe} & \cv{arm.GSM.maj_k.olmo7i.A1M0.9} & \cv{arm.GSM.maj_k.olmo7i.A1CK0.9} \\
Phi-3.5-mini-I & \cv{arm.GSM.maj_k.phi35.GREEDY} & \cv{arm.GSM.maj_k.phi35.SOFT} & \cv{arm.GSM.maj_k.phi35.SOFTT} & \cv{arm.GSM.maj_k.phi35.TOPP0.9} & \cv{arm.GSM.maj_k.phi35.TOPP0.95} & \cv{arm.GSM.maj_k.phi35.ALG0.9} & \cv{arm.GSM.maj_k.phi35.ALG0.95} & \cv{arm.GSM.maj_k.phi35.ALGcap} & \cv{arm.GSM.maj_k.phi35.MINP0.1} & \cv{arm.GSM.maj_k.phi35.MINPe} & \cv{arm.GSM.maj_k.phi35.A1M0.9} & \cv{arm.GSM.maj_k.phi35.A1CK0.9} \\
Granite-3.3-8B-I & \cv{arm.GSM.maj_k.granite.GREEDY} & \cv{arm.GSM.maj_k.granite.SOFT} & \cv{arm.GSM.maj_k.granite.SOFTT} & \cv{arm.GSM.maj_k.granite.TOPP0.9} & \cv{arm.GSM.maj_k.granite.TOPP0.95} & \cv{arm.GSM.maj_k.granite.ALG0.9} & \cv{arm.GSM.maj_k.granite.ALG0.95} & \cv{arm.GSM.maj_k.granite.ALGcap} & \cv{arm.GSM.maj_k.granite.MINP0.1} & \cv{arm.GSM.maj_k.granite.MINPe} & \cv{arm.GSM.maj_k.granite.A1M0.9} & \cv{arm.GSM.maj_k.granite.A1CK0.9} \\
Mistral-7B-I & \cv{arm.GSM.maj_k.mistral7i.GREEDY} & \cv{arm.GSM.maj_k.mistral7i.SOFT} & \cv{arm.GSM.maj_k.mistral7i.SOFTT} & \cv{arm.GSM.maj_k.mistral7i.TOPP0.9} & \cv{arm.GSM.maj_k.mistral7i.TOPP0.95} & \cv{arm.GSM.maj_k.mistral7i.ALG0.9} & \cv{arm.GSM.maj_k.mistral7i.ALG0.95} & \cv{arm.GSM.maj_k.mistral7i.ALGcap} & \cv{arm.GSM.maj_k.mistral7i.MINP0.1} & \cv{arm.GSM.maj_k.mistral7i.MINPe} & \cv{arm.GSM.maj_k.mistral7i.A1M0.9} & \cv{arm.GSM.maj_k.mistral7i.A1CK0.9} \\
\multicolumn{13}{@{}l}{\emph{MATH-500 majority vote of 4 (\%)}} \\
Qwen2.5-7B-I & \cv{arm.MATH.maj_k.qwen7i.GREEDY} & \cv{arm.MATH.maj_k.qwen7i.SOFT} & \cv{arm.MATH.maj_k.qwen7i.SOFTT} & \cv{arm.MATH.maj_k.qwen7i.TOPP0.9} & \cv{arm.MATH.maj_k.qwen7i.TOPP0.95} & \cv{arm.MATH.maj_k.qwen7i.ALG0.9} & \cv{arm.MATH.maj_k.qwen7i.ALG0.95} & \cv{arm.MATH.maj_k.qwen7i.ALGcap} & \cv{arm.MATH.maj_k.qwen7i.MINP0.1} & \cv{arm.MATH.maj_k.qwen7i.MINPe} & \cv{arm.MATH.maj_k.qwen7i.A1M0.9} & \cv{arm.MATH.maj_k.qwen7i.A1CK0.9} \\
OLMo-2-7B-I & \cv{arm.MATH.maj_k.olmo7i.GREEDY} & \cv{arm.MATH.maj_k.olmo7i.SOFT} & \cv{arm.MATH.maj_k.olmo7i.SOFTT} & \cv{arm.MATH.maj_k.olmo7i.TOPP0.9} & \cv{arm.MATH.maj_k.olmo7i.TOPP0.95} & \cv{arm.MATH.maj_k.olmo7i.ALG0.9} & \cv{arm.MATH.maj_k.olmo7i.ALG0.95} & \cv{arm.MATH.maj_k.olmo7i.ALGcap} & \cv{arm.MATH.maj_k.olmo7i.MINP0.1} & \cv{arm.MATH.maj_k.olmo7i.MINPe} & \cv{arm.MATH.maj_k.olmo7i.A1M0.9} & \cv{arm.MATH.maj_k.olmo7i.A1CK0.9} \\
Phi-3.5-mini-I & \cv{arm.MATH.maj_k.phi35.GREEDY} & \cv{arm.MATH.maj_k.phi35.SOFT} & \cv{arm.MATH.maj_k.phi35.SOFTT} & \cv{arm.MATH.maj_k.phi35.TOPP0.9} & \cv{arm.MATH.maj_k.phi35.TOPP0.95} & \cv{arm.MATH.maj_k.phi35.ALG0.9} & \cv{arm.MATH.maj_k.phi35.ALG0.95} & \cv{arm.MATH.maj_k.phi35.ALGcap} & \cv{arm.MATH.maj_k.phi35.MINP0.1} & \cv{arm.MATH.maj_k.phi35.MINPe} & \cv{arm.MATH.maj_k.phi35.A1M0.9} & \cv{arm.MATH.maj_k.phi35.A1CK0.9} \\
Granite-3.3-8B-I & \cv{arm.MATH.maj_k.granite.GREEDY} & \cv{arm.MATH.maj_k.granite.SOFT} & \cv{arm.MATH.maj_k.granite.SOFTT} & \cv{arm.MATH.maj_k.granite.TOPP0.9} & \cv{arm.MATH.maj_k.granite.TOPP0.95} & \cv{arm.MATH.maj_k.granite.ALG0.9} & \cv{arm.MATH.maj_k.granite.ALG0.95} & \cv{arm.MATH.maj_k.granite.ALGcap} & \cv{arm.MATH.maj_k.granite.MINP0.1} & \cv{arm.MATH.maj_k.granite.MINPe} & \cv{arm.MATH.maj_k.granite.A1M0.9} & \cv{arm.MATH.maj_k.granite.A1CK0.9} \\
Mistral-7B-I & \cv{arm.MATH.maj_k.mistral7i.GREEDY} & \cv{arm.MATH.maj_k.mistral7i.SOFT} & \cv{arm.MATH.maj_k.mistral7i.SOFTT} & \cv{arm.MATH.maj_k.mistral7i.TOPP0.9} & \cv{arm.MATH.maj_k.mistral7i.TOPP0.95} & \cv{arm.MATH.maj_k.mistral7i.ALG0.9} & \cv{arm.MATH.maj_k.mistral7i.ALG0.95} & \cv{arm.MATH.maj_k.mistral7i.ALGcap} & \cv{arm.MATH.maj_k.mistral7i.MINP0.1} & \cv{arm.MATH.maj_k.mistral7i.MINPe} & \cv{arm.MATH.maj_k.mistral7i.A1M0.9} & \cv{arm.MATH.maj_k.mistral7i.A1CK0.9} \\
\multicolumn{13}{@{}l}{\emph{GSM8K distinct parsed answers per problem}} \\
Qwen2.5-7B-I & \cv{arm.GSM.distinct_answers.qwen7i.GREEDY} & \cv{arm.GSM.distinct_answers.qwen7i.SOFT} & \cv{arm.GSM.distinct_answers.qwen7i.SOFTT} & \cv{arm.GSM.distinct_answers.qwen7i.TOPP0.9} & \cv{arm.GSM.distinct_answers.qwen7i.TOPP0.95} & \cv{arm.GSM.distinct_answers.qwen7i.ALG0.9} & \cv{arm.GSM.distinct_answers.qwen7i.ALG0.95} & \cv{arm.GSM.distinct_answers.qwen7i.ALGcap} & \cv{arm.GSM.distinct_answers.qwen7i.MINP0.1} & \cv{arm.GSM.distinct_answers.qwen7i.MINPe} & \cv{arm.GSM.distinct_answers.qwen7i.A1M0.9} & \cv{arm.GSM.distinct_answers.qwen7i.A1CK0.9} \\
OLMo-2-7B-I & \cv{arm.GSM.distinct_answers.olmo7i.GREEDY} & \cv{arm.GSM.distinct_answers.olmo7i.SOFT} & \cv{arm.GSM.distinct_answers.olmo7i.SOFTT} & \cv{arm.GSM.distinct_answers.olmo7i.TOPP0.9} & \cv{arm.GSM.distinct_answers.olmo7i.TOPP0.95} & \cv{arm.GSM.distinct_answers.olmo7i.ALG0.9} & \cv{arm.GSM.distinct_answers.olmo7i.ALG0.95} & \cv{arm.GSM.distinct_answers.olmo7i.ALGcap} & \cv{arm.GSM.distinct_answers.olmo7i.MINP0.1} & \cv{arm.GSM.distinct_answers.olmo7i.MINPe} & \cv{arm.GSM.distinct_answers.olmo7i.A1M0.9} & \cv{arm.GSM.distinct_answers.olmo7i.A1CK0.9} \\
Phi-3.5-mini-I & \cv{arm.GSM.distinct_answers.phi35.GREEDY} & \cv{arm.GSM.distinct_answers.phi35.SOFT} & \cv{arm.GSM.distinct_answers.phi35.SOFTT} & \cv{arm.GSM.distinct_answers.phi35.TOPP0.9} & \cv{arm.GSM.distinct_answers.phi35.TOPP0.95} & \cv{arm.GSM.distinct_answers.phi35.ALG0.9} & \cv{arm.GSM.distinct_answers.phi35.ALG0.95} & \cv{arm.GSM.distinct_answers.phi35.ALGcap} & \cv{arm.GSM.distinct_answers.phi35.MINP0.1} & \cv{arm.GSM.distinct_answers.phi35.MINPe} & \cv{arm.GSM.distinct_answers.phi35.A1M0.9} & \cv{arm.GSM.distinct_answers.phi35.A1CK0.9} \\
Granite-3.3-8B-I & \cv{arm.GSM.distinct_answers.granite.GREEDY} & \cv{arm.GSM.distinct_answers.granite.SOFT} & \cv{arm.GSM.distinct_answers.granite.SOFTT} & \cv{arm.GSM.distinct_answers.granite.TOPP0.9} & \cv{arm.GSM.distinct_answers.granite.TOPP0.95} & \cv{arm.GSM.distinct_answers.granite.ALG0.9} & \cv{arm.GSM.distinct_answers.granite.ALG0.95} & \cv{arm.GSM.distinct_answers.granite.ALGcap} & \cv{arm.GSM.distinct_answers.granite.MINP0.1} & \cv{arm.GSM.distinct_answers.granite.MINPe} & \cv{arm.GSM.distinct_answers.granite.A1M0.9} & \cv{arm.GSM.distinct_answers.granite.A1CK0.9} \\
Mistral-7B-I & \cv{arm.GSM.distinct_answers.mistral7i.GREEDY} & \cv{arm.GSM.distinct_answers.mistral7i.SOFT} & \cv{arm.GSM.distinct_answers.mistral7i.SOFTT} & \cv{arm.GSM.distinct_answers.mistral7i.TOPP0.9} & \cv{arm.GSM.distinct_answers.mistral7i.TOPP0.95} & \cv{arm.GSM.distinct_answers.mistral7i.ALG0.9} & \cv{arm.GSM.distinct_answers.mistral7i.ALG0.95} & \cv{arm.GSM.distinct_answers.mistral7i.ALGcap} & \cv{arm.GSM.distinct_answers.mistral7i.MINP0.1} & \cv{arm.GSM.distinct_answers.mistral7i.MINPe} & \cv{arm.GSM.distinct_answers.mistral7i.A1M0.9} & \cv{arm.GSM.distinct_answers.mistral7i.A1CK0.9} \\
\multicolumn{13}{@{}l}{\emph{WritingPrompts looping generations (\%)}} \\
Qwen2.5-0.5B & \cv{arm.OE.loop_frac.qwen05.GREEDY} & \cv{arm.OE.loop_frac.qwen05.SOFT} & \cv{arm.OE.loop_frac.qwen05.SOFTT} & \cv{arm.OE.loop_frac.qwen05.TOPP0.9} & \cv{arm.OE.loop_frac.qwen05.TOPP0.95} & \cv{arm.OE.loop_frac.qwen05.ALG0.9} & \cv{arm.OE.loop_frac.qwen05.ALG0.95} & \cv{arm.OE.loop_frac.qwen05.ALGcap} & \cv{arm.OE.loop_frac.qwen05.MINP0.1} & \cv{arm.OE.loop_frac.qwen05.MINPe} & \cv{arm.OE.loop_frac.qwen05.A1M0.9} & \cv{arm.OE.loop_frac.qwen05.A1CK0.9} \\
Mistral-7B & \cv{arm.OE.loop_frac.mistral7.GREEDY} & \cv{arm.OE.loop_frac.mistral7.SOFT} & \cv{arm.OE.loop_frac.mistral7.SOFTT} & \cv{arm.OE.loop_frac.mistral7.TOPP0.9} & \cv{arm.OE.loop_frac.mistral7.TOPP0.95} & \cv{arm.OE.loop_frac.mistral7.ALG0.9} & \cv{arm.OE.loop_frac.mistral7.ALG0.95} & \cv{arm.OE.loop_frac.mistral7.ALGcap} & \cv{arm.OE.loop_frac.mistral7.MINP0.1} & \cv{arm.OE.loop_frac.mistral7.MINPe} & \cv{arm.OE.loop_frac.mistral7.A1M0.9} & \cv{arm.OE.loop_frac.mistral7.A1CK0.9} \\
OLMo-2-7B & \cv{arm.OE.loop_frac.olmo7.GREEDY} & \cv{arm.OE.loop_frac.olmo7.SOFT} & \cv{arm.OE.loop_frac.olmo7.SOFTT} & \cv{arm.OE.loop_frac.olmo7.TOPP0.9} & \cv{arm.OE.loop_frac.olmo7.TOPP0.95} & \cv{arm.OE.loop_frac.olmo7.ALG0.9} & \cv{arm.OE.loop_frac.olmo7.ALG0.95} & \cv{arm.OE.loop_frac.olmo7.ALGcap} & \cv{arm.OE.loop_frac.olmo7.MINP0.1} & \cv{arm.OE.loop_frac.olmo7.MINPe} & \cv{arm.OE.loop_frac.olmo7.A1M0.9} & \cv{arm.OE.loop_frac.olmo7.A1CK0.9} \\
\multicolumn{13}{@{}l}{\emph{WritingPrompts self-BLEU-4}} \\
Qwen2.5-0.5B & \cv{arm.OE.selfbleu4.qwen05.GREEDY} & \cv{arm.OE.selfbleu4.qwen05.SOFT} & \cv{arm.OE.selfbleu4.qwen05.SOFTT} & \cv{arm.OE.selfbleu4.qwen05.TOPP0.9} & \cv{arm.OE.selfbleu4.qwen05.TOPP0.95} & \cv{arm.OE.selfbleu4.qwen05.ALG0.9} & \cv{arm.OE.selfbleu4.qwen05.ALG0.95} & \cv{arm.OE.selfbleu4.qwen05.ALGcap} & \cv{arm.OE.selfbleu4.qwen05.MINP0.1} & \cv{arm.OE.selfbleu4.qwen05.MINPe} & \cv{arm.OE.selfbleu4.qwen05.A1M0.9} & \cv{arm.OE.selfbleu4.qwen05.A1CK0.9} \\
Mistral-7B & \cv{arm.OE.selfbleu4.mistral7.GREEDY} & \cv{arm.OE.selfbleu4.mistral7.SOFT} & \cv{arm.OE.selfbleu4.mistral7.SOFTT} & \cv{arm.OE.selfbleu4.mistral7.TOPP0.9} & \cv{arm.OE.selfbleu4.mistral7.TOPP0.95} & \cv{arm.OE.selfbleu4.mistral7.ALG0.9} & \cv{arm.OE.selfbleu4.mistral7.ALG0.95} & \cv{arm.OE.selfbleu4.mistral7.ALGcap} & \cv{arm.OE.selfbleu4.mistral7.MINP0.1} & \cv{arm.OE.selfbleu4.mistral7.MINPe} & \cv{arm.OE.selfbleu4.mistral7.A1M0.9} & \cv{arm.OE.selfbleu4.mistral7.A1CK0.9} \\
OLMo-2-7B & \cv{arm.OE.selfbleu4.olmo7.GREEDY} & \cv{arm.OE.selfbleu4.olmo7.SOFT} & \cv{arm.OE.selfbleu4.olmo7.SOFTT} & \cv{arm.OE.selfbleu4.olmo7.TOPP0.9} & \cv{arm.OE.selfbleu4.olmo7.TOPP0.95} & \cv{arm.OE.selfbleu4.olmo7.ALG0.9} & \cv{arm.OE.selfbleu4.olmo7.ALG0.95} & \cv{arm.OE.selfbleu4.olmo7.ALGcap} & \cv{arm.OE.selfbleu4.olmo7.MINP0.1} & \cv{arm.OE.selfbleu4.olmo7.MINPe} & \cv{arm.OE.selfbleu4.olmo7.A1M0.9} & \cv{arm.OE.selfbleu4.olmo7.A1CK0.9} \\
\multicolumn{13}{@{}l}{\emph{CNN/DailyMail distinct-4 across the two summaries}} \\
Qwen2.5-7B-I & \cv{arm.SUM.distinct4_across_k.qwen7i.GREEDY} & \cv{arm.SUM.distinct4_across_k.qwen7i.SOFT} & \cv{arm.SUM.distinct4_across_k.qwen7i.SOFTT} & \cv{arm.SUM.distinct4_across_k.qwen7i.TOPP0.9} & \cv{arm.SUM.distinct4_across_k.qwen7i.TOPP0.95} & \cv{arm.SUM.distinct4_across_k.qwen7i.ALG0.9} & \cv{arm.SUM.distinct4_across_k.qwen7i.ALG0.95} & \cv{arm.SUM.distinct4_across_k.qwen7i.ALGcap} & \cv{arm.SUM.distinct4_across_k.qwen7i.MINP0.1} & \cv{arm.SUM.distinct4_across_k.qwen7i.MINPe} & \cv{arm.SUM.distinct4_across_k.qwen7i.A1M0.9} & \cv{arm.SUM.distinct4_across_k.qwen7i.A1CK0.9} \\
OLMo-2-7B-I & \cv{arm.SUM.distinct4_across_k.olmo7i.GREEDY} & \cv{arm.SUM.distinct4_across_k.olmo7i.SOFT} & \cv{arm.SUM.distinct4_across_k.olmo7i.SOFTT} & \cv{arm.SUM.distinct4_across_k.olmo7i.TOPP0.9} & \cv{arm.SUM.distinct4_across_k.olmo7i.TOPP0.95} & \cv{arm.SUM.distinct4_across_k.olmo7i.ALG0.9} & \cv{arm.SUM.distinct4_across_k.olmo7i.ALG0.95} & \cv{arm.SUM.distinct4_across_k.olmo7i.ALGcap} & \cv{arm.SUM.distinct4_across_k.olmo7i.MINP0.1} & \cv{arm.SUM.distinct4_across_k.olmo7i.MINPe} & \cv{arm.SUM.distinct4_across_k.olmo7i.A1M0.9} & \cv{arm.SUM.distinct4_across_k.olmo7i.A1CK0.9} \\
Phi-3.5-mini-I & \cv{arm.SUM.distinct4_across_k.phi35.GREEDY} & \cv{arm.SUM.distinct4_across_k.phi35.SOFT} & \cv{arm.SUM.distinct4_across_k.phi35.SOFTT} & \cv{arm.SUM.distinct4_across_k.phi35.TOPP0.9} & \cv{arm.SUM.distinct4_across_k.phi35.TOPP0.95} & \cv{arm.SUM.distinct4_across_k.phi35.ALG0.9} & \cv{arm.SUM.distinct4_across_k.phi35.ALG0.95} & \cv{arm.SUM.distinct4_across_k.phi35.ALGcap} & \cv{arm.SUM.distinct4_across_k.phi35.MINP0.1} & \cv{arm.SUM.distinct4_across_k.phi35.MINPe} & \cv{arm.SUM.distinct4_across_k.phi35.A1M0.9} & \cv{arm.SUM.distinct4_across_k.phi35.A1CK0.9} \\
Granite-3.3-8B-I & \cv{arm.SUM.distinct4_across_k.granite.GREEDY} & \cv{arm.SUM.distinct4_across_k.granite.SOFT} & \cv{arm.SUM.distinct4_across_k.granite.SOFTT} & \cv{arm.SUM.distinct4_across_k.granite.TOPP0.9} & \cv{arm.SUM.distinct4_across_k.granite.TOPP0.95} & \cv{arm.SUM.distinct4_across_k.granite.ALG0.9} & \cv{arm.SUM.distinct4_across_k.granite.ALG0.95} & \cv{arm.SUM.distinct4_across_k.granite.ALGcap} & \cv{arm.SUM.distinct4_across_k.granite.MINP0.1} & \cv{arm.SUM.distinct4_across_k.granite.MINPe} & \cv{arm.SUM.distinct4_across_k.granite.A1M0.9} & \cv{arm.SUM.distinct4_across_k.granite.A1CK0.9} \\
Mistral-7B-I & \cv{arm.SUM.distinct4_across_k.mistral7i.GREEDY} & \cv{arm.SUM.distinct4_across_k.mistral7i.SOFT} & \cv{arm.SUM.distinct4_across_k.mistral7i.SOFTT} & \cv{arm.SUM.distinct4_across_k.mistral7i.TOPP0.9} & \cv{arm.SUM.distinct4_across_k.mistral7i.TOPP0.95} & \cv{arm.SUM.distinct4_across_k.mistral7i.ALG0.9} & \cv{arm.SUM.distinct4_across_k.mistral7i.ALG0.95} & \cv{arm.SUM.distinct4_across_k.mistral7i.ALGcap} & \cv{arm.SUM.distinct4_across_k.mistral7i.MINP0.1} & \cv{arm.SUM.distinct4_across_k.mistral7i.MINPe} & \cv{arm.SUM.distinct4_across_k.mistral7i.A1M0.9} & \cv{arm.SUM.distinct4_across_k.mistral7i.A1CK0.9} \\
\bottomrule
\end{tabular}
\end{table*}

\begin{table*}[!htb]
\caption{Paired differences from top-p at $p=0.9$ in percentage points, with 95\% confidence intervals from a paired bootstrap over problems (10{,}000 resamples).}
\label{tab:ci}
\scriptsize
\setlength{\tabcolsep}{3pt}
\begin{tabular}{@{}llrrrrrr@{}}
\toprule
& & \multicolumn{2}{c}{\textsc{BetaCut} $-$ top-p} & \multicolumn{2}{c}{\textsc{ThreshTop} (sim.) $-$ top-p} & \multicolumn{2}{c}{Soft$_{.95}$ $-$ top-p} \\
Task & Model & pass@$k$ & accuracy & pass@$k$ & accuracy & pass@$k$ & accuracy \\
\midrule
GSM8K & Qwen2.5-7B-I & \cv{ci.GSM.pk.qwen7i.ALG0.9} & \cv{ci.GSM.acc.qwen7i.ALG0.9} & \cv{ci.GSM.pk.qwen7i.A1CK0.9} & \cv{ci.GSM.acc.qwen7i.A1CK0.9} & \cv{ci.GSM.pk.qwen7i.SOFTT} & \cv{ci.GSM.acc.qwen7i.SOFTT} \\
 & OLMo-2-7B-I & \cv{ci.GSM.pk.olmo7i.ALG0.9} & \cv{ci.GSM.acc.olmo7i.ALG0.9} & \cv{ci.GSM.pk.olmo7i.A1CK0.9} & \cv{ci.GSM.acc.olmo7i.A1CK0.9} & \cv{ci.GSM.pk.olmo7i.SOFTT} & \cv{ci.GSM.acc.olmo7i.SOFTT} \\
 & Phi-3.5-mini-I & \cv{ci.GSM.pk.phi35.ALG0.9} & \cv{ci.GSM.acc.phi35.ALG0.9} & \cv{ci.GSM.pk.phi35.A1CK0.9} & \cv{ci.GSM.acc.phi35.A1CK0.9} & \cv{ci.GSM.pk.phi35.SOFTT} & \cv{ci.GSM.acc.phi35.SOFTT} \\
 & Granite-3.3-8B-I & \cv{ci.GSM.pk.granite.ALG0.9} & \cv{ci.GSM.acc.granite.ALG0.9} & \cv{ci.GSM.pk.granite.A1CK0.9} & \cv{ci.GSM.acc.granite.A1CK0.9} & \cv{ci.GSM.pk.granite.SOFTT} & \cv{ci.GSM.acc.granite.SOFTT} \\
 & Mistral-7B-I & \cv{ci.GSM.pk.mistral7i.ALG0.9} & \cv{ci.GSM.acc.mistral7i.ALG0.9} & \cv{ci.GSM.pk.mistral7i.A1CK0.9} & \cv{ci.GSM.acc.mistral7i.A1CK0.9} & \cv{ci.GSM.pk.mistral7i.SOFTT} & \cv{ci.GSM.acc.mistral7i.SOFTT} \\
MATH-500 & Qwen2.5-7B-I & \cv{ci.MATH.pk.qwen7i.ALG0.9} & \cv{ci.MATH.acc.qwen7i.ALG0.9} & \cv{ci.MATH.pk.qwen7i.A1CK0.9} & \cv{ci.MATH.acc.qwen7i.A1CK0.9} & \cv{ci.MATH.pk.qwen7i.SOFTT} & \cv{ci.MATH.acc.qwen7i.SOFTT} \\
 & OLMo-2-7B-I & \cv{ci.MATH.pk.olmo7i.ALG0.9} & \cv{ci.MATH.acc.olmo7i.ALG0.9} & \cv{ci.MATH.pk.olmo7i.A1CK0.9} & \cv{ci.MATH.acc.olmo7i.A1CK0.9} & \cv{ci.MATH.pk.olmo7i.SOFTT} & \cv{ci.MATH.acc.olmo7i.SOFTT} \\
 & Phi-3.5-mini-I & \cv{ci.MATH.pk.phi35.ALG0.9} & \cv{ci.MATH.acc.phi35.ALG0.9} & \cv{ci.MATH.pk.phi35.A1CK0.9} & \cv{ci.MATH.acc.phi35.A1CK0.9} & \cv{ci.MATH.pk.phi35.SOFTT} & \cv{ci.MATH.acc.phi35.SOFTT} \\
 & Granite-3.3-8B-I & \cv{ci.MATH.pk.granite.ALG0.9} & \cv{ci.MATH.acc.granite.ALG0.9} & \cv{ci.MATH.pk.granite.A1CK0.9} & \cv{ci.MATH.acc.granite.A1CK0.9} & \cv{ci.MATH.pk.granite.SOFTT} & \cv{ci.MATH.acc.granite.SOFTT} \\
 & Mistral-7B-I & \cv{ci.MATH.pk.mistral7i.ALG0.9} & \cv{ci.MATH.acc.mistral7i.ALG0.9} & \cv{ci.MATH.pk.mistral7i.A1CK0.9} & \cv{ci.MATH.acc.mistral7i.A1CK0.9} & \cv{ci.MATH.pk.mistral7i.SOFTT} & \cv{ci.MATH.acc.mistral7i.SOFTT} \\
HumanEval & Qwen2.5-Coder-7B-I & \cv{ci.CODE.pk.qcoder.ALG0.9} & \cv{ci.CODE.acc.qcoder.ALG0.9} & \cv{ci.CODE.pk.qcoder.A1CK0.9} & \cv{ci.CODE.acc.qcoder.A1CK0.9} & \cv{ci.CODE.pk.qcoder.SOFTT} & \cv{ci.CODE.acc.qcoder.SOFTT} \\
 & Qwen2.5-7B-I & \cv{ci.CODE.pk.qwen7i.ALG0.9} & \cv{ci.CODE.acc.qwen7i.ALG0.9} & \cv{ci.CODE.pk.qwen7i.A1CK0.9} & \cv{ci.CODE.acc.qwen7i.A1CK0.9} & \cv{ci.CODE.pk.qwen7i.SOFTT} & \cv{ci.CODE.acc.qwen7i.SOFTT} \\
 & Granite-3.3-8B-I & \cv{ci.CODE.pk.granite.ALG0.9} & \cv{ci.CODE.acc.granite.ALG0.9} & \cv{ci.CODE.pk.granite.A1CK0.9} & \cv{ci.CODE.acc.granite.A1CK0.9} & \cv{ci.CODE.pk.granite.SOFTT} & \cv{ci.CODE.acc.granite.SOFTT} \\
\bottomrule
\end{tabular}
\end{table*}

\begin{table}[!htb]
\caption{Writing with an instruction-style prompt template: distinct-4 (share of looping generations), 500 prompts.}
\label{tab:fmt}
\scriptsize
\begin{tabular}{@{}lcccc@{}}
\toprule
Model & Greedy & Top-p .9 & \textsc{BetaCut} .9 & \textsc{ThreshTop} (sim.) \\
\midrule
Qwen2.5-0.5B & \cv{fmt.qwen05.GREEDY.d4} (\cv{fmt.qwen05.GREEDY.loop}) & \cv{fmt.qwen05.TOPP0.9.d4} (\cv{fmt.qwen05.TOPP0.9.loop}) & \cv{fmt.qwen05.ALG0.9.d4} (\cv{fmt.qwen05.ALG0.9.loop}) & \cv{fmt.qwen05.A1CK0.9.d4} (\cv{fmt.qwen05.A1CK0.9.loop}) \\
Mistral-7B & \cv{fmt.mistral7.GREEDY.d4} (\cv{fmt.mistral7.GREEDY.loop}) & \cv{fmt.mistral7.TOPP0.9.d4} (\cv{fmt.mistral7.TOPP0.9.loop}) & \cv{fmt.mistral7.ALG0.9.d4} (\cv{fmt.mistral7.ALG0.9.loop}) & \cv{fmt.mistral7.A1CK0.9.d4} (\cv{fmt.mistral7.A1CK0.9.loop}) \\
OLMo-2-7B & \cv{fmt.olmo7.GREEDY.d4} (\cv{fmt.olmo7.GREEDY.loop}) & \cv{fmt.olmo7.TOPP0.9.d4} (\cv{fmt.olmo7.TOPP0.9.loop}) & \cv{fmt.olmo7.ALG0.9.d4} (\cv{fmt.olmo7.ALG0.9.loop}) & \cv{fmt.olmo7.A1CK0.9.d4} (\cv{fmt.olmo7.A1CK0.9.loop}) \\
\bottomrule
\end{tabular}
\end{table}

\section{Pre-registrations}
\label{app:prereg}
Table~\ref{tab:prereg} gives the first 16 hexadecimal digits of the SHA-256 hash and the freeze time (UTC) for each protocol. Later protocols state what was known when we froze them. The entries marked ``after review'' address questions raised by language-model reviewers after the main results existed (see the AI Use section). They do not change the earlier decision rules.
The distribution and generation studies used four A100 GPUs, and CKKS ran on two multi-core CPU servers. Independent jobs ran in parallel, so protocols frozen on the same day could finish that day.
The deviation logs document changes after a freeze, including the switch to vLLM, the correction to majority voting before we read the decisions, and a failed logging hook. The full logs are retained in the study archive.

\begin{table}[!htb]
\caption{Pre-registrations in chronological order of freezing (UTC; an entry with only a date gives the day the file was written).}
\label{tab:prereg}
\small
\setlength{\tabcolsep}{3.5pt}
\begin{tabular}{@{}p{3.5cm}ll@{}}
\toprule
Protocol & SHA-256 (prefix) & Frozen at \\
\midrule
distribution study, first stage & \texttt{4c70f14c29ea767e} & 2026-11-29 14:02:39 \\
corrected-operator design, simulation & \texttt{20c766e72bac375f} & 2026-11-29 14:11:22 \\
operator design, synthetic inputs & \texttt{3bba256d9936ddf9} & 2026-11-29 14:13:40 \\
operator design, sampler metric & \texttt{bc87ce82cf1b1c79} & 2026-11-29 14:19:13 \\
operator design, CKKS attempt & \texttt{c5de5f1bed17a031} & 2026-11-29 14:31:49 \\
fresh-prompt replication & \texttt{789793382c535776} & 2026-11-29 16:41:26 \\
full study (distribution, downstream, CKKS acceptance) & \texttt{5310c5e347ce046f} & 2026-11-29 16:56:33 \\
temperature-only approximation & \texttt{2ceadb053b3f7bd5} & 2026-11-29 17:48:34 \\
CKKS configuration C1 & \texttt{8c826883d44bf2f4} & 2026-11-29 18:14:16 \\
152K-token vocabulary & \texttt{99a38fb6cc5cbea3} & 2026-11-29 18:35:46 \\
generation engine switch & \texttt{7a5b7f693517281b} & 2026-11-29 20:36:25 \\
downstream arm for the CKKS schedule & \texttt{00d6ed84c9e70631} & 2026-11-29 22:28:12 \\
logging-robust snapshots & \texttt{1271528e9a34cb67} & 2026-11-29 22:57:09 \\
held-out temperature, tuned-softmax arm, prompt format (after review) & \texttt{b366f1141a280855} & 2026-11-30 00:03:56 \\
CKKS stress set (after review) & \texttt{9b42376a03814b92} & 2026-11-30 00:06:46 \\
uniform ternary secrets (after review) & \texttt{451489bb4582efea} & 2026-11-30 00:26:39 \\
real-projection repair of the failed position (after review) & \texttt{905764bbd0108fed} & 2026-11-30 00:50:28 \\
uniform ternary, all 20 rows (after review) & \texttt{d0f03a8c22a6e0fa} & 2026-11-30 01:23:12 \\
152K vocabulary, 10 positions (after review) & \texttt{112bfa59d520a490} & 2026-11-30 01:23:12 \\
softmax-only CKKS baseline (after review) & \texttt{431ab85a51c9acad} & 2026-11-30 01:23:51 \\
uniform ternary with real projection (after review) & \texttt{06e99641a4cc313c} & 2026-11-30 01:42:03 \\
real projection on small-margin rows (after review) & \texttt{0ce7e7543e924a96} & 2026-11-30 01:44:24 \\
uniform ternary, level schedule (after review) & \texttt{2ca3d4f97671a829} & 2026-11-30 02:57:46 \\
152K vocabulary with real projection (after review) & \texttt{99db5d9df505fab9} & 2026-11-30 02:58:30 \\
uniform ternary, amended weight gate (after review) & \texttt{e8fa2b5498a04894} & 2026-11-30 04:21:33 \\
matched-support min-p arm (after review) & \texttt{a091fc2cbae536fd} & 2026-11-30 11:41:41 \\
held-out CKKS positions (after review) & \texttt{53f4026c9cc7cd55} & 2026-11-30 11:48:52 \\
\bottomrule
\end{tabular}
\end{table}

\clearpage
\end{document}